\documentclass[twocolumn, trackchanges]{aastex701}

\usepackage{amsmath}
\usepackage{booktabs}

\newcommand{\pg}[1]{}
\newcommand{\ksf}[1]{}
\newcommand{\rw}[1]{}
\newcommand{\mbh}{M_\mathrm{BH}}

\usepackage[section]{placeins}
\usepackage[normalem]{ulem}
\usepackage{enumitem}

\begin{document}
\title{Learning AGN Properties from Redshift to Black Hole Mass with\\ Low-Resolution Gaia XP Spectra 
}
\shorttitle{Learning AGN Properties with Gaia XP}
\shortauthors{P. Gontard et al.}

\author[0009-0007-3508-7563]{Paul Gontard}
\affiliation{Department of Physics, Stanford University, Stanford, CA 94305, USA}
\email{pgontard@stanford.edu}

\author[0000-0001-8764-7103]{Kate Storey-Fisher}
\affiliation{Kavli Institute for Particle Astrophysics and Cosmology and Department of Physics, Stanford University, Stanford, CA 94305, USA}
\email{kstoreyf@stanford.edu}

\author[0000-0003-2229-011X]{Risa H. Wechsler}
\affiliation{Department of Physics, Stanford University, Stanford, CA 94305, USA}
\affiliation{Kavli Institute for Particle Astrophysics and Cosmology and Department of Physics, Stanford University, Stanford, CA 94305, USA}
\affiliation{SLAC National Accelerator Laboratory, Menlo Park, CA 94025, USA}
\email{wechsler@stanford.edu}

\author[orcid=0000-0001-5139-1978]{Andjelka B.~Kova\v{c}evi\'{c}}
\affiliation{Department of Astronomy, Faculty of Mathematics,
University of Belgrade, Studentski trg 16, 11000 Belgrade, Serbia}
\email{andjelka.kovacevic@matf.bg.ac.rs}

\author[orcid=0000-0002-1134-4015]{Dragana Ili\'{c}}
\affiliation{Department of Astronomy, Faculty of Mathematics,
University of Belgrade, Studentski trg 16, 11000 Belgrade, Serbia}
\affiliation{Hamburger Sternwarte,
Universit\"{a}t Hamburg, Gojenbergsweg 112, D-21029 Hamburg, Germany}
\email{dragana.ilic@matf.bg.ac.rs}

\author[orcid=0009-0005-4206-0727]{Nandita Das}
\affiliation{Department of Astronomy, Faculty of Mathematics,
University of Belgrade, Studentski trg 16, 11000 Belgrade, Serbia}
\email{nandita.das@alumni.uniroma2.eu}

\correspondingauthor{Paul Gontard}
\email{pgontard@stanford.edu}

\begin{abstract}
Large samples of property measurements for active galactic nuclei (AGN) are critical for studies of AGN astrophysics and cosmology.
Such measurements typically rely on higher-resolution spectra, but low-resolution spectra also encode AGN properties.
We investigate the information content of the low-resolution Gaia XP spectra of AGN, using $\sim$115,000 sources with spectra released in Gaia DR3 identified in the Quaia quasar catalog. 
Using transformer-based networks, we train models to predict redshifts, line properties, luminosities, and black hole masses, based on $\sim$35,000 quasars with property estimates from SDSS single-epoch spectra.
We find that our redshift estimates reduce the fraction of catastrophic outliers ($|\Delta z|>0.1$) compared to Gaia redshifts by $\sim$3.5$\times$.
The model accurately predicts continuum luminosities, with redshift information allowing for significant improvements over photometry alone; for line properties, the spectrum encodes some information beyond redshifts, most notably for $H\alpha$ and $H\beta$, but with more limited accuracy.
We predict black hole masses with a scatter of 0.26 dex compared to SDSS single-epoch estimates, reduced from 0.32 dex with photometry alone and 0.29 dex when incorporating the redshift, demonstrating that some mass information is encoded in the spectra.
Against 16 reverberation-mapping masses, our predictions show 0.36 dex RMSE and a +0.34 dex median offset, similar to the SDSS single-epoch masses themselves (+0.26 dex) for the same objects. 
The XP spectra thus carry robust redshift, luminosity, and line-strength information, and limited but usable width information for some lines, setting expectations for AGN demographics from Gaia DR4 and other low-resolution surveys.
\end{abstract}


\section{Introduction} 
\label{sec:introduction}
Supermassive black holes (SMBHs) are thought to reside at the center of all mature galaxies, and are often observed in active phases, accreting matter as active galactic nuclei (AGN). The AGN standard model consists of a central SMBH surrounded by an accretion disk of ionized gas, the broad-line region (BLR) of more diffuse gas (named for its broad emission signatures in the AGN spectrum), and an enclosing dusty torus \citep{Antonucci1993, UrryPadovani1995, Wandel1999, Trump_2009, Netzer2015, Padovani2017, ricci2026unificationmodelsactivegalactic}. Complex processes of gas accretion power AGN emission across the electromagnetic spectrum and drive gaseous outflows that influence the local environment and the system itself. This ``AGN feedback'' impacts galaxy formation as well as cosmic structure~\citep{SilkRees1998, King2003}, and accounting for these feedback effects is necessary to accurately model observables such as the stellar-to-halo mass relation \citep{Croton2006, Dubois2012, Gatti2015, Sijacki2015, Pillepich2018, Venturi_2019}. 

Quasars are a subclass of AGN characterized by their extreme luminosities, which make them observable out to the highest redshifts, with multi-wavelength emission that allows us to investigate phenomena from the growth of SMBHs to the formation of cosmic structure. The most distant quasars allow us to probe the early universe: the existence of such sources less than a billion years after the Big Bang constrains the formation of the first SMBHs \citep{Banados2018, Wang2021}, while absorption signatures of intervening neutral hydrogen in their spectra trace reionization \citep{MiraldaEscude1998, Fan2006, Davies2018}. As biased tracers of the dark matter distribution, quasars enable studies of cosmology at high redshifts where observations of galaxies become scarce, including the growth of structure \citep{Busca2013, DESI:2024uvr, DESI:2025zgx} and primordial non-Gaussianity \citep{Castorina2019,Mueller2022,Cagliari2023,Fondi2026}. These analyses rely on precise redshift measurements as well as AGN property measurements for studies of SMBH formation histories.

Physical property measurements are foundational to the study of AGN. One key property of the AGN system is the mass of the central supermassive black hole, but observational challenges complicate direct measurements for these often distant sources. Although black hole masses can be obtained from observational signatures of SMBHs, such as their imprint on the dynamics of gas \citep{Davies2004, Malkan2008} and stars \citep{Tremaine2002, Onken2007}, these techniques are no longer viable for distant sources. 
Reverberation mapping (RM; \citealt{1972ApJ...171..467B, 1982ApJ...255..419B}) utilizes time-domain information to address this challenge. The variable emission of the accretion disk passes through the broad-line region and is re-emitted as broad emission lines, and the time delay of these signatures is set by the light travel time across the broad-line region; multi-epoch spectra can be used to measure the lag and thereby compute its radius.
Assuming virialized gas, the broad-line region radius and velocity width of the emission line can be used to obtain the black hole mass. 
While RM masses are highly accurate, the need for time-intensive observing campaigns limits measurements to small samples \citep{bentz_agn_2015, 2021iSci...24j2557C, Yu2023-xl, Shen2024}.

In order to measure AGN properties for larger samples, we can employ observed correlations with the features of single-epoch spectra. The widths of broad emission features correspond to the virial velocity of the broad-line region gas, while monochromatic continuum luminosities ($L_{\rm \lambda}$) at specified wavelengths encode the radius of the broad-line region. We can then use these spectral property measurements in the virial equation (Equation~\ref{eq:viral_equation}) to obtain the mass of the central black hole, with constants empirically calibrated on RM measurements. As this requires simplifying assumptions about the source geometry and gas dynamics, as well as systematics associated with measuring spectral line widths, single-epoch virial masses carry systematic uncertainties of $\sim$0.4--0.5 dex compared to RM masses \citep{Wandel1999,Kaspi2000, Vestergaard2002, bentz_radiusluminosity_2009, Shen2011-lm, Shen2013TheMassOfQuasars}. 

Studies of AGN for both astrophysics and cosmology rely on robust redshift estimates. Although the highest-quality redshifts are produced by dedicated spectroscopic surveys, we can still obtain valuable redshift estimates from lower-resolution spectra or photospectra (composed of photometric data from contiguous wavelength bands). Photospectra have been used to obtain quasar redshifts to high precision for surveys such as the Subaru Cosmic Evolution Survey 20 \citep{Taniguchi2015}, J-PAS \citep{Benitez2014,Bonoli2021,PerezRafols2023}, and SPHEREx \citep{Davies2026,Stepney2026}.

Our understanding of active galactic nuclei has been significantly advanced by large samples of AGN property measurements from single-epoch spectroscopy.
Data from wide-field spectroscopic surveys such as the Sloan Digital Sky Survey (SDSS) and Dark Energy Spectroscopic Instrument (DESI) have been used to produce large AGN property catalogs \citep{wu_catalog_2022, pan_iron-corrected_2025}. These catalogs have enabled a variety of downstream analyses including machine-learning-based black hole mass estimation \citep{Yong2023}, AGN variability studies with Gaia variable sources \citep{Helias2025}, and X-ray AGN obscuration and host property studies \citep{Mountrichas2026}. 
Low-resolution spectra and photospectra, though available for larger samples of sources across more of the sky, present a challenge for traditional spectral-fitting approaches.
However, promising work with data from wide-field photometric surveys has found multi-band photometry to attain sufficient spectral resolution to resolve broad emission features and approximate narrow-line feature positions \citep{Benitez2014,Taniguchi2015,Alarcon2021,MartinezSolaeche2021}. 
For instance, \cite{chaves-montero_black_2022} obtain black hole mass estimates with scatter within 0.07--0.4 dex of SDSS single-epoch masses from simulated miniJPAS photospectra by forward-modeling quasar observations to estimate the expected widths of emission features, mitigating bias from coarsely resolved features. 

Machine learning methods present a powerful alternative to traditional fitting approaches for extracting information from spectra.
Deep learning has been successfully employed to infer physical properties from stellar spectra \citep{Guiglion2024,Buck2024,LuHL2026,Leung2024}, and from galaxy and quasar spectra \citep{Pat2022,Pistis2025,Parker2024}. 
Recently, \cite{lu_287872_2025} used a machine learning approach to infer black hole masses from SDSS quasar spectra, trained on a subset of sources with directly measured $\mbh$ from reverberation mapping.
They predict $\mbh$ to 0.40 dex scatter from reverberation mapping, within the systematic error threshold for single-epoch virial estimators. 
ML methods are especially promising for lower-resolution data, as they are adept at learning subtle features and correlations while avoiding the challenges of spectral fitting.

The Gaia mission, launched by ESA in 2013 \citep{GaiaPrusti2016}, presents a promising new opportunity for inferring AGN properties for sources across the full sky. Gaia provides low-resolution ($R\approx30$--100) optical spectra from the Blue and Red Photometers (BP/RP), combined into a single ``XP'' spectrum \citep{Carrasco_2021}. XP spectra were available in DR3 for a subset of bright, high signal-to-noise sources ($G<17.65$) and $\sim$163,000 additional quasar candidates \citep{2023A&A...674A...2D,BailerJones2023}, and DR4 now includes XP spectra for all sources up to the instrument detection limit \citep{gaia_dr4_overview_2026}. Gaia DR3 identified 6.6 million quasar candidates \citep{BailerJones2023}, from which the Gaia--unWISE quasar catalog, Quaia (\S\ref{subsec:datasets_Quaia}), selects a cleaner, all-sky sample by combining Gaia with unWISE infrared photometry \citep{lang_unwise_2014, storey-fisher_quaia_2024}. Both catalogs provide quasar redshift estimates: Gaia's quasar classifier, QSOC, estimates redshifts ($z_{\rm QSOC}$) from the XP spectra \citep{Delchambre2023}, but these estimates are subject to catastrophic failures from line misidentifications, and Quaia improves on $z_{\rm QSOC}$ with spectrophotometric redshifts ($z_{\rm Quaia}$) from a $k$-nearest-neighbors ($k$NN) model trained on SDSS spectroscopic redshifts, using photometry from Gaia and unWISE. Gaia data have also been used for studies of AGN  properties such as variability, leading to the development of the high-purity Gaia Variable AGN Sample \citep[GLEAN;][]{Carnerero_2023}.
Thus far, the Quaia quasars have primarily been used as cosmological tracers \citep{alonso_quaia_lensing_2023, Fabbian2026}, but the sample also presents an opportunity to study the AGN themselves: data products like the XP spectra of Quaia quasars will allow us to broaden AGN studies beyond spectroscopic survey footprints. 

In this work, we investigate the information content of the $R\approx30$--100 Gaia XP spectra available for $\approx$115,000 Quaia sources for AGN properties such as redshifts, emission line properties, and black hole masses. We use a deep learning approach based on transformers, training two models: a redshift model, which predicts redshifts from the observed-frame XP spectrum alone, and a property estimation model, which predicts continuum luminosities, broad-line properties and black hole masses from the XP spectrum, shifted to the rest frame with our predicted redshifts, together with Gaia and WISE photometry. Our fiducial models are trained on a subset of labeled sources with SDSS redshifts \citep{lyke_sloan_2020} and property measurements from the DR16Q AGN properties catalog \citep{wu_catalog_2022}, respectively; we also explore using labels from DESI. We investigate the spectral information content by comparing results from our fiducial property model to models trained on photometry and redshift alone. Our results pave the way for extracting AGN property information from the full sample of XP spectra and time-series data available in Gaia DR4.

This paper is organized as follows. In \S\ref{sec:datasets}, we detail our key datasets, introducing the Gaia XP spectra, the Quaia quasar catalog, and spectroscopic label catalogs from SDSS DR16Q and DESI. We outline AGN property estimation methods in \S\ref{sec:methods_agn_props}, and describe our machine learning pipeline in \S\ref{sec:methods_ml}. In \S\ref{sec:results}, we present our model predictions, including redshifts, spectral properties, and black hole masses; we then investigate the features driving the property estimates, and validate our $\mbh$ predictions against reverberation mapping.
We discuss the implications of our results in \S\ref{sec:discussion}, and summarize our findings and conclude in \S\ref{sec:conclusions}.

\section{Datasets}
\label{sec:datasets}

\begin{figure}[t!]
    \centering
    \includegraphics[width=\linewidth]{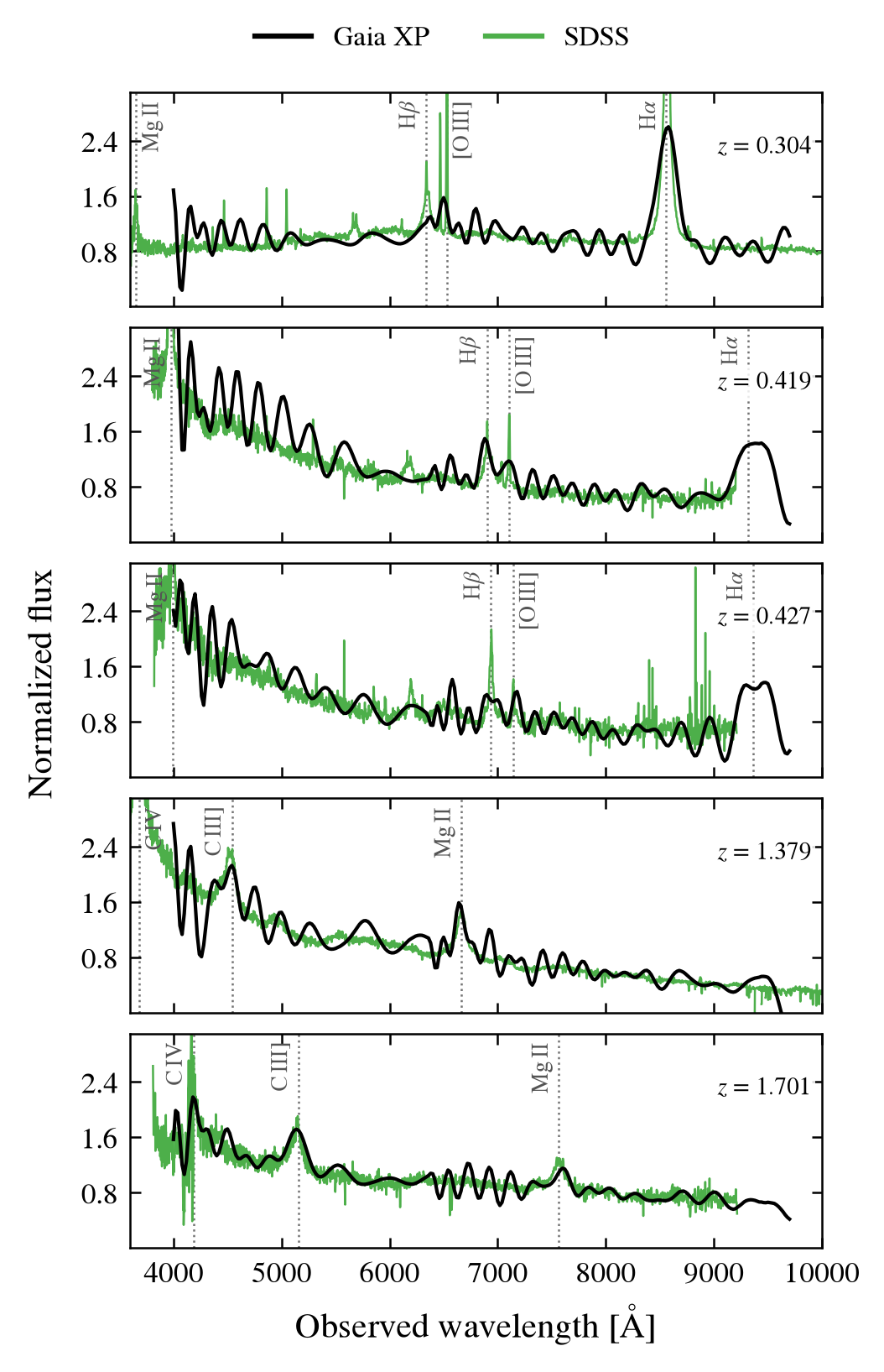}
    \caption{Gaia XP spectra (black) for five randomly selected sources in the matched training sample of Quaia quasars with XP spectra in Gaia DR3 and SDSS property estimates, overlaid on the corresponding SDSS spectrum (green).  (SDSS spectra are included for visualization purposes: only derived SDSS properties are used in this work.) The SDSS redshift of each source is specified on the corresponding panel, as well as key emission features.}
    \label{fig:spec_overlay}
\end{figure}

\subsection{Gaia XP Spectra}
\label{subsec:datasets_gaia_and_xp}
The Gaia survey releases two key spectroscopic data products, high-resolution spectra from the Radial Velocity Spectrometer \citep[RVS;][]{GaiaDR3_GSPSpec_2023} and low-resolution optical spectra from the Blue and Red Photometers \citep[BP and RP;][]{2023A&A...674A...2D,montegriffo_gaia_2023}. The low-resolution spectra range in spectral resolution from $R\approx30$--$100$ and span a wavelength range of 330 to 680 nm (BP) and 640 to 1050 nm (RP). The BP and RP wavelength channels are then combined into a single BP/RP (``XP'') spectrum in flux per unit time as a function of wavelength, sampled along a 343-pixel grid \citep{montegriffo_dr4_2026}. In DR3, the XP spectra are constructed from a basis set of 55 Gauss--Hermite coefficients per photometer. 

These spectra are available in Gaia DR3 for a subset of bright, high signal-to-noise objects within a $G$-band magnitude cut of $G < 17.65$ as well as for additional extragalactic sources, including $\sim$163,000 quasar candidates \citep{Carrasco_2021,BailerJones2023}. We access the BP/RP spectra in combined, wavelength-sampled, and calibrated form using the GaiaXPy package \citep{gaiaxpy_2_1_5}. 

\subsection{Quaia, the Gaia--unWISE Quasar Catalog}
\label{subsec:datasets_Quaia}
The Quaia quasar catalog \citep{storey-fisher_quaia_2024} is an all-sky spectrophotometric quasar sample constructed from the $\sim$6.6 million quasar candidates identified in Gaia DR3 \citep{BailerJones2023}.
Gaia released initial redshift estimates from their QSOC pipeline based on fitting simulated templates to the XP spectra \citep{Delchambre2023}, which have reasonable precision but a significant fraction of catastrophic outliers.
Quaia combines these Gaia DR3 quasar candidates (\S\ref{subsec:datasets_gaia_and_xp}) with the unWISE reprocessing \citep{lang_unwise_2014} of the NASA Wide-field Infrared Survey Explorer (WISE) mid-infrared survey \citep{wright_wide-field_2010}, as well as spectroscopically confirmed quasars from Sloan Digital Sky Survey Data Release 16 (SDSS DR16Q, \citealt{2020ApJS..249....3A,lyke_sloan_2020}).
These datasets allow Quaia to reduce contamination from stars and galaxies by learning optimal proper motion and color cuts.
Quaia significantly improves the Gaia redshift estimates by training a $k$-nearest neighbors ($k$NN) model on SDSS spectroscopic redshifts, using Gaia and WISE photometry and the initial Gaia redshift estimates as inputs. 
The resulting catalog includes 1,295,502 quasar candidates in the full $G < 20.5$ sample, of which 
115,104 sources have an XP spectrum released in DR3.
The sources with released spectra are on the brighter end, with 20.1\% of objects with $G<18$ and 99.9\% with $G<19$. We show XP spectra for five of these sources in Figure~\ref{fig:spec_overlay}, with SDSS spectra overlaid for illustrative purposes to highlight the difference in resolution. The characteristic ringing in the XP spectrum around sharp features such as emission lines is a result of the Gauss--Hermite basis \citep{Carrasco_2021, montegriffo_gaia_2023}.
We compute the signal-to-noise ratio (S/N) of each XP spectrum by taking the median over the pixels of the observed-frame spectrum of the ratio of  absolute flux to flux uncertainty (both provided by GaiaXPy for the calibrated, sampled spectra; \citealt{gaiaxpy_2_1_5}).
Because the XP spectra are constructed from a finite set of basis coefficients, the uncertainties of neighboring pixels are strongly correlated, so we use this quantity only as a relative measure of spectral quality (Figure~\ref{fig:mbh_function_of}).

\subsection{SDSS DR16Q}
\label{subsec:datasets_sdss_dr16q}
The 16th data release of the Sloan Digital Sky Survey (SDSS) provides a vast spectroscopic dataset with optical spectra ranging in spectral resolution from $R \approx$ 1,500--2,600 \citep{2020ApJS..249....3A, lyke_sloan_2020}. The SDSS DR16Q quasar catalog \citep{lyke_sloan_2020} contains 750,414 quasars over a $\sim$9,400 $\rm deg^2$ footprint and spanning a broad redshift range ($0.1 \leq z \leq 6.1$). The DR16Q quasar redshifts (\texttt{$Z_\mathrm{DR16Q}$} in \citealt{wu_catalog_2022}) enhance the main pipeline redshifts with template fitting to the full SDSS spectra and visual inspection when available \citep{lyke_sloan_2020}. We perform a cross-match of this catalog to our sample of Quaia sources with XP spectra, obtaining N=35,943 sources within a $1''$ separation threshold and no redshift quality warnings (\texttt{ZWARN}\,$=0$), which we use as a training set for our redshift and property estimation (\S\ref{subsec:ml_methods_training_set}). 

For the AGN properties, we use the estimates provided in the SDSS DR16Q properties catalog \citep{wu_catalog_2022}, with spectral properties (continuum luminosities, line fluxes, equivalent widths, and full widths at half maximum for the H$\alpha$, H$\beta$, \ion{C}{4} and \ion{Mg}{2} lines) obtained from spectral fitting, as well as black hole masses. The catalog adopts the fiducial mass recipes used by \cite{Shen2011-lm} for their catalog of SDSS DR7 quasar properties \citep{2009ApJS..182..543A}, with the calibrations of \cite{vestergaard_determining_2006} against reverberation mapping masses for H$\beta$ and \ion{C}{4}, and a \ion{Mg}{2} calibration matched to the H$\beta$ masses. We discuss $\mbh$ estimation with single-epoch virial estimators in \S\ref{sec:methods_agn_props}.

\subsection{DESI DR1}
\label{desi_dr1}
We also investigate using redshifts and AGN spectral property estimates from the Dark Energy Spectroscopic Instrument (DESI).  
DESI provides high-precision spectroscopy at $R\sim$2,000--5,000 for 18.7 million objects, of which $\sim$1.6M quasars, in the first public data release with a five-year footprint of 14,000 deg$^2$ \citep[DR1;][]{2026AJ....171..285D}. 
We obtain DESI quasar redshifts from the DR1 Iron spectroscopic source catalogs for the quasar (QSO) tracer \citep{chaussidon_target_2023, alexander_desi_2023}. The QSO redshift catalogs include improved quasar redshifts from QuasarNET \citep{busca_balland_2018} and quality flags (\texttt{ZCAT\_PRIMARY, SPECTYPE==QSO, ZWARN==0}). Our DESI redshift training sample is composed of 29,404 matches of this catalog to our Quaia XP sources within a $1''$ radius threshold; further detail is provided in \S\ref{subsec:ml_methods_training_set}. 

For AGN properties, we use the \cite{pan_iron-corrected_2025} catalog of iron-corrected black hole masses currently available for DR1. The catalog provides black hole masses from single-epoch spectra using the \ion{Mg}{2} line for sources in a redshift range $0.6<z<1.6$, based on spectral properties (the \ion{Mg}{2} line width, the continuum luminosity at 3000\,\AA, and the strength of the Fe\,\textsc{ii} emission) measured with the DASpec spectral-fitting code \citep{2024zndo..12702951D}. Alongside the iron-corrected masses, the catalog provides uncorrected masses for the same objects, computed from the same DASpec properties with the \citet{Shen2011-lm} R--L relation, which we use to isolate the effect of the iron correction (\S\ref{subsec:results_desi_comp}). Our DESI property-prediction model also implements multi-target learning, predicting the \ion{Mg}{2} FWHM and $L_{3000}$ alongside $\mbh$. 
We obtain N=12,374 DESI $\mbh$ catalog matches to our sample of Quaia sources with XP spectra within a  $1''$ radius threshold. We explore this DESI sample in \S\ref{subsec:results_desi_comp}, but we choose to adopt the SDSS catalog as our fiducial labels due to its broader redshift range that provides a larger training sample.

\section{Measuring AGN Properties} \label{sec:methods_agn_props}

\subsection{Redshift Estimation}
\label{subsec:methods_z_estimation}

Redshifts can be estimated by identifying emission lines in AGN spectra.
In this work, we train a machine learning model to learn a mapping from the low-resolution XP spectra in the observed frame to measurements from high-resolution spectra.
These redshift estimates are then used for our fiducial property prediction model. 

Following the methodology outlined in \cite{storey-fisher_quaia_2024}, we combine our model redshift estimates with $z_{\rm QSOC}$ predictions. The combination enables us to improve on either estimate alone, defaulting to the higher-precision $z_{\rm QSOC}$ for small discrepancies between $z_{\rm QSOC}$ and $z_{\rm model}$, but adopting the model estimate in cases of strong disagreement, which are likely to be line misidentification (aliasing) by the QSOC pipeline \citep{Delchambre2023, BailerJones2023}.

Defining the agreement as $\Delta z_{\rm MQ} = |z_{\rm model} - z_{\rm QSOC}|/(1 + z_{\rm QSOC})$, the final combined redshift is given by
\begin{equation}
z_{\rm XP} = (1 - f)\, z_{\rm model} + f\, z_{\rm QSOC},
\label{eq:combine}
\end{equation}
\begin{equation}
f = \begin{cases}
1 & \Delta z_{\rm MQ} \le \Delta z_{\rm min}, \\[2pt]
0 & \Delta z_{\rm MQ} \ge \Delta z_{\rm max}, \\[2pt]
\dfrac{\Delta z_{\rm max} - \Delta z_{\rm MQ}}{\Delta z_{\rm max} - \Delta z_{\rm min}} & \text{otherwise,}
\end{cases}
\label{eq:combine_f}
\end{equation}
where $\Delta z_{\rm min}$ is the threshold below which we keep the QSOC redshift and $\Delta z_{\rm max}$ is the threshold above which we adopt $z_{\rm model}$, with a linear blend between them. Following the Quaia procedure, we set $\Delta z_{\rm min}=0.05$ and $\Delta z_{\rm max}=0.1$.

To evaluate the accuracy of our predicted redshifts compared to the fiducial SDSS and DESI spectroscopic redshifts, we compute
$\Delta z = (z_{\rm pred} - z_{\rm spec})/(1 + z_{\rm spec})$
for each object, and quantify precision and accuracy with $\sigma_{68}$, half the 16th--84th percentile range of $\Delta z$, and the fractions of objects with $|\Delta z|$ above 0.01, 0.1, and 0.2.

\subsection{Spectral Properties}
\label{subsec:methods_spec_props}
Studies of AGN rely on measurements of their physical properties, which can be inferred from optical spectra. Under the AGN unification model, Type 1 AGN are defined as AGN viewed such that the dusty torus is not along the line of sight, making broad emission lines observable in the spectrum \citep{Antonucci1993,UrryPadovani1995,Netzer2015,RamosAlmeidaRicci2017,ricci2026unificationmodelsactivegalactic}. Their spectrum consists of a roughly power-law continuum corresponding to the accretion disk, and broad emission lines that depend on the kinematics and physical conditions of the broad-line region. Emission from the narrow-line region results in a narrow-line contribution to the broad emission lines, as well as narrow forbidden lines. The strongest of these emission features accessible in the optical across the observable redshift range are Ly$\alpha$, \ion{C}{4}, \ion{Mg}{2}, H$\beta$, and H$\alpha$. Positions of emission features in the spectrum also encode the source's redshift. 

\begin{figure*}[t!]
    \centering
    \includegraphics[width=\textwidth]{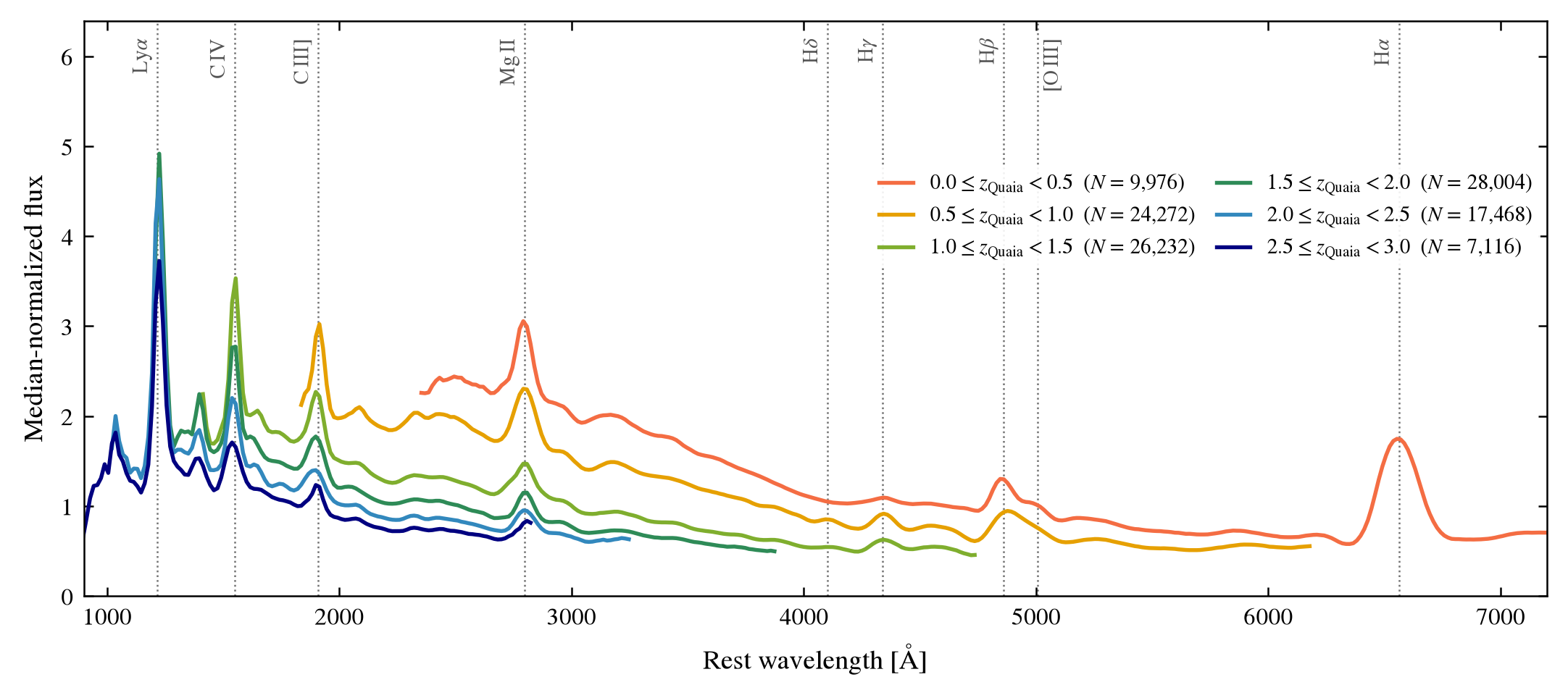}\caption{Spectra stacked in bins of Quaia redshift, $z_\mathrm{Quaia}$, for Quaia objects with an XP spectrum released in  Gaia DR3, interpolated onto a common rest wavelength grid. We observe that the \ion{Mg}{2} line is best covered for the redshift range of the XP spectra; this line, alongside H$\beta$ and \ion{C}{4}, is used to produce the black hole mass estimates from the single-epoch estimator used as labels in this work.}
    \label{fig:stacked_spec}
\end{figure*}

Figure~\ref{fig:stacked_spec} shows stacked XP spectra in redshift bins for all Quaia sources with XP spectra available in Gaia DR3 (\S\ref{subsec:datasets_Quaia}), shifted to the rest frame with the Quaia-estimated redshift. Stacking the spectra makes the emission features more clearly visible by suppressing the noise, as seen in Figure~\ref{fig:spec_overlay}, of the individual spectra. We observe that strong H$\alpha$ broad line, in the rest-frame window for a small subset of our sources at $z \lesssim 0.5$. The \ion{Mg}{2} line, visible at $0.18 \lesssim z \lesssim 2.75$, falls within the XP wavelength range for the largest fraction of the sample, followed by \ion{C}{4}, visible at $1.13 \lesssim z \lesssim 5.78$, and finally H$\beta$, visible below $z \lesssim 1.16$.

In this work, we focus on a set of spectral properties relevant to black hole mass estimation as well as other physical AGN properties. We estimate continuum luminosities, full widths at half maximum (FWHM), line fluxes, and equivalent widths (EW) for four emission lines used in single-epoch black hole mass estimation R--L relations: \ion{C}{4}, \ion{Mg}{2}, $\rm H\beta$, and $\rm H\alpha$, and the continuum luminosities at specified wavelengths in  the rest frame (in \AA): $L_{\rm 1350}, L_{\rm 3000}, L_{\rm 5100}$. We also predict the rest-frame equivalent widths of the UV and optical Fe\,\textsc{ii} emission, measured by \cite{wu_catalog_2022} over 2250--2650\,\AA\ (near \ion{Mg}{2}) and 4434--4684\,\AA\ (near H$\beta$), respectively.

The continuum luminosities and FWHMs are used to estimate the black hole mass, while EWs and fluxes can enable downstream studies such as the Baldwin effect, the anti-correlation between the equivalent width of a broad emission line (most prominently \ion{C}{4}) and the continuum luminosity of the AGN \citep{baldwin_1977, shields_2007, bian_2012}. The line fluxes can also be used to obtain line luminosities, which can be employed in single-epoch $\mbh$ estimators as for H$\alpha$ in \cite{Greene_2005}.

\subsection{$\mbh$ Estimation: Empirically Calibrated R--L Relations} 
\label{subsec:methods_bh_mass}
The masses of nearby supermassive black holes can be measured using observable signatures of their gravitational influence on the environment, such as ionized gas kinematics \citep{Davies2004, Malkan2008} and stellar velocity dispersions \citep{Tremaine2002, Onken2007}. However, at cosmological distances we can no longer rely on these techniques.

Multi-epoch spectroscopy can enable measurement of black hole masses for distant sources using the technique of \textit{reverberation mapping} (RM; e.g., \citealt{1972ApJ...171..467B, 1982ApJ...255..419B, 2021iSci...24j2557C}). The continuum emission from the accretion disk is highly variable, and gas in the broad-line region absorbs the ionizing radiation emitted from the continuum, re-emitting it as broad emission lines. This results in variations in emission line fluxes in response to the continuum, delayed by the light travel time from the accretion disk to the broad-line region. By monitoring the source over time with multi-epoch spectroscopy, we can measure this time delay, or lag $\tau$, between the variations in the continuum and in the broad lines. The radius of the broad-line region is then given by $R_{\rm BLR} = c\tau$. Then, under the assumption that the gas of the broad-line region is in virial equilibrium, the mass of the central black hole can be computed from the virial equation,

\begin{equation}
\label{eq:viral_equation}
    \mbh = f\frac{R_{\rm BLR} {\Delta V}^2}{G}
\end{equation}

where \textit{f} denotes the virial factor, a function of the kinematics and geometry of the broad line region \citep{bentz_agn_2015, nigoche-netro_virial_2022}, $R_\mathrm{BLR}$ is the radius of the broad line region, $G$ is the gravitational constant, and $\Delta V$ is the velocity width of the specified emission line, which can be derived from the full width at half maximum \citep[FWHM;][]{Greene_2005}.

Given that RM masses require high-quality, time-intensive observations, techniques have been developed to estimate black hole masses from single-epoch spectra. Single-epoch virial estimators use observed trends in the Doppler broadening of emission signatures from the broad line region and accretion disk to enable black hole mass estimation \citep{Vestergaard2002,  Greene_2005, vestergaard_determining_2006, bentz_radiusluminosity_2009}. 
Because the broad-line region forms where the ionizing flux from the accretion disk is high enough to produce the broad lines, and this flux falls off as $L/R^2$, more luminous AGN have larger broad-line regions. This radius-luminosity (R-L) relation is expressed as follows:

\begin{equation}
\label{eq:R_L_relation}
{\rm log}\,(R_{\rm BLR}) = K + \alpha\ {\rm log}\,(\lambda L_{\lambda}/10^{44}\,{\rm erg\,s^{-1}}),
\end{equation}

where $\lambda L_\lambda$ denotes the monochromatic continuum luminosity at specified wavelength $\lambda$ near the corresponding emission line (1350\,\AA\ for \ion{C}{4}, 3000\,\AA\ for \ion{Mg}{2}, and 5100\,\AA\ for H$\beta$), i.e., the luminosity per unit wavelength $L_\lambda$ multiplied by $\lambda$, which has units of erg\,s$^{-1}$; throughout, $L_{1350}$, $L_{3000}$ and $L_{5100}$ denote $\lambda L_\lambda$ at the given wavelengths. The slope $\alpha$ parametrizes the scaling of the broad-line region size with luminosity: photoionization predicts $\alpha\approx0.5$. The normalization constant $K$ and slope $\alpha$ are calibrated from reverberation mapping lag measurements. 
 
We then obtain the single-epoch estimator for a chosen line by substituting the line FWHM for the velocity width and using the R--L relation for $R_{\rm BLR}$:

\begin{equation}
\begin{split}
\log \left(\frac{M_{\rm BH,vir}}{M_\odot}\right) ={} & a + b\log \left(\frac{L}{10^{44}\,{\rm erg\,s^{-1}}}\right) \\
& + c\log \left(\frac{\rm FWHM}{\rm km\,s^{-1}}\right) ~,
\end{split}
\end{equation}
where $a, b, c$ are the parameters for the empirical fit to RM measurements.
Other works such as \cite{pan_iron-corrected_2025} have highlighted the importance of correcting for iron emission in the AGN spectrum, which we explore in \S\ref{subsec:results_desi_comp}.

\subsection{Luminosity \& Derived Properties}
\label{subsec:methods_lum_spec_props}
The bolometric luminosity, $L_{\text{bol}}$, is the total source luminosity over all wavelengths, which can be obtained directly as the integral under the spectral energy distribution (SED) curve:
\begin{equation}
    L_{\text{bol}} = \int_{0}^{\infty} L_{\lambda} \, d\lambda = \ln(10) \int_{-\infty}^{\infty} \lambda L_{\lambda} \, d(\log_{10} \lambda).
\end{equation}
Measuring the full SED requires multi-wavelength observations from the X-ray to the infrared, which are not available for most quasars. We therefore measure $L_{\text{bol}}$ from the single-epoch spectrum using observed trends between bolometric luminosity and continuum luminosity at a specified wavelength: the bolometric luminosity is obtained from a given monochromatic luminosity by applying the corresponding bolometric correction factor, BC, calibrated with SED fitting,
\begin{equation}
    L_{\rm bol} = \mathrm{BC} \times \lambda L_\lambda~.
\end{equation}
We derive the bolometric luminosity from our predicted continuum luminosities following the recipe of the SDSS DR16Q properties catalog \citep{wu_catalog_2022}. We employ $L_{3000}$ with $\mathrm{BC}_{3000}=5.15$ whenever available, having been found to be less affected by contamination from the host flux than $L_{5100}$ and less sensitive to variability or reddening effects than $L_{1350}$, as described in \citet{wu_catalog_2022}. We otherwise use $L_{5100}$ ($\mathrm{BC}_{5100}=9.26$) at low redshift or $L_{1350}$ ($\mathrm{BC}_{1350}=3.81$) at high redshift \citep{2006ApJS..166..470R, Shen2011-lm}. We also provide estimates using the $\mathrm{BC}_{3000} = 3.72 \pm 0.68$ from a more recent analysis by \cite{chen2025estimatingbolometricluminositiestype} that revises previous estimates using self-organizing maps.

From the bolometric luminosity, we then compute the Eddington ratio, $\lambda_{\rm Edd} = L_{\rm bol}/L_{\rm Edd}$, which quantifies the proximity of the AGN's intrinsic luminosity to the Eddington luminosity. The Eddington luminosity is the theoretical maximum luminosity at the Eddington limit, determined by $\mbh$ and the opacity of the infalling material, at which radiation pressure from electron scattering counters the gravitational attraction of the SMBH: 
\begin{equation*}
    L_{\rm Edd}=\frac{4\pi c G M_{\rm BH} m_{p}}{\sigma_{T}}
\end{equation*} 
where $\sigma_{\rm T}$ is the Thomson cross-section for the electron, $c$ is the speed of light, $G$ the gravitational constant, and $m_{\rm p}$ the proton mass.

Under the assumption of pure hydrogen composition for the AGN gas, the Eddington luminosity is defined as 
\begin{equation*}
    L_\mathrm{Edd} = 1.26\times10^{38}(\mbh/M_{\odot}) \, \mathrm{erg\,s^{-1}} ~.
\end{equation*}

We use this value of $L_{\rm Edd}$ to compute $\lambda_{\rm Edd}$ from our predicted bolometric luminosities, as in the SDSS DR16Q AGN properties catalog (\S\ref{subsec:datasets_sdss_dr16q}; \citealt{wu_catalog_2022}).

We can derive properties of interest to understanding the growth and dynamics of AGN. Simplifying assumptions about the geometry of the AGN system allow us to estimate its rate of accretion, of interest to constraining AGN formation mechanisms and dating their emergence on cosmological timescales (e.g., \citealt{Trump_2009, 2016ApJ...825..126D}).

We compute the dimensionless accretion rate parameter, $\dot{\mathcal{M}} = \dot{M}c^2/L_{\rm Edd}$, i.e., the mass accretion rate $\dot{M}$ in units of the Eddington accretion rate. For a standard thin accretion disk \citep{ShakuraSunyaev1973}, the optical emission of the outer disk depends only on the accretion rate and the black hole mass, so that $\dot{\mathcal{M}}$ can be estimated from $L_{5100}$ and $\mbh$ without a bolometric correction \citep{2016ApJ...825..126D}:
\begin{equation}
\dot{\mathcal{M}} = 20.1 \left(\ell _{44}/\cos i \right)^{3/2} m_7^{-2},
\end{equation}

where $\ell _{44} =  L_{5100}/10^{44}\,{\rm erg\,s^{-1}}$ is a rescaling of the monochromatic continuum luminosity at rest wavelength $5100\,\AA$ and $m_7 =  M_{\rm BH}/10^7 M_\odot$.

\section{Machine Learning Methods} 
\label{sec:methods_ml}
\begin{figure*}[t!]
    \centering
    \includegraphics[width=\textwidth]{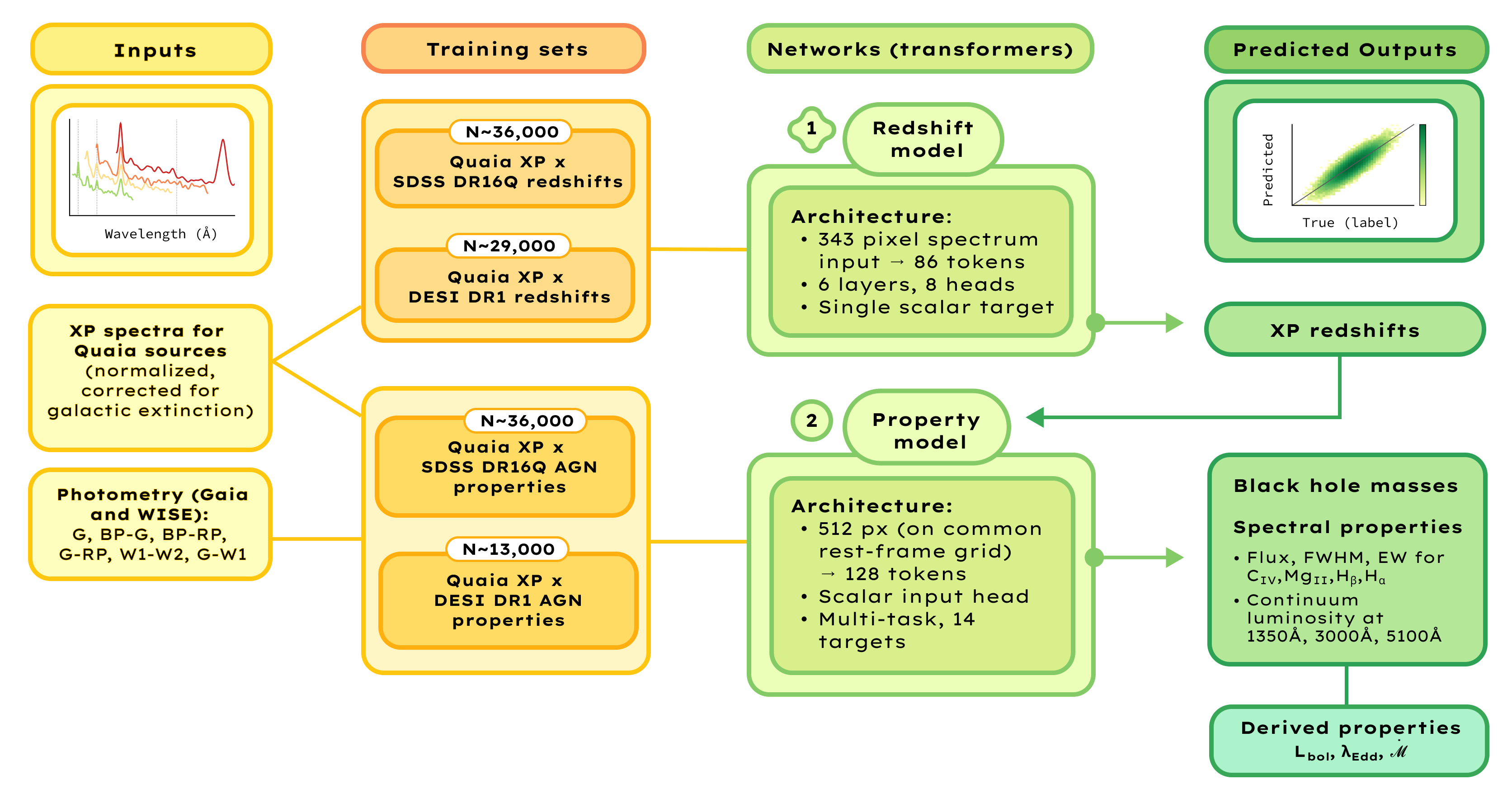}
    \caption{Overview of the AGN redshift and property estimation pipelines. Each (property, redshift) model is trained on a subset of XP spectra with measured properties from SDSS (the training set), from which we produce predicted labels for our target properties: (1) redshifts and (2) black hole masses and key spectral properties: line fluxes and full widths at half maximum (FWHM) for four key emission lines: H$\alpha$, H$\beta$, \ion{C}{4} and \ion{Mg}{2}. The XP redshifts from (1) feed into the property-estimation model as an additional input to the scalar head. We then evaluate the predictions against the true values available from the label catalog for the objects in the held-out test set. Finally, we compute the derived property columns: bolometric luminosity, Eddington ratio, and dimensionless accretion rate parameter.
    }
    \label{fig:flowchart}
\end{figure*}

In Figure~\ref{fig:flowchart}, we provide a schematic overview of our AGN redshift and property estimation pipelines.  We detail each component of our pipeline and machine learning methods in the following section. 

\subsection{Labeled Training Sample}
\label{subsec:ml_methods_training_set}
The labeled training set consists of a sample of quasars obtained from a $1''$ radius threshold angular cross-match between objects in the full Quaia $G <20.5$ sample (\S\ref{subsec:datasets_Quaia}) with XP spectra available from Gaia DR3 (\S\ref{subsec:datasets_gaia_and_xp}) and measured properties from the SDSS DR16Q quasar properties catalog (\S\ref{subsec:datasets_sdss_dr16q}). 
We impose minimal quality cuts, restricting to objects with confident SDSS redshifts (\verb|ZWARN == 0|) and positive, valid black hole masses (\verb|LOGMBH|), which results in 35,907 objects. We then use the SDSS DR16Q properties catalog as labels for the spectral properties. 
We also train a separate model to predict redshifts, using the same cross-matched subset as above for the SDSS redshifts. 

As a comparison, we also train models with labels based on DESI data (\S\ref{desi_dr1}). 
The DESI redshift model is trained on matches between DESI DR1 quasars with redshifts and Quaia objects with an XP spectrum within a $1''$ radius, resulting in 29,404 sources. 
The property-estimation model is trained on 12,374 Quaia XP objects matched to sources in the \citet{pan_iron-corrected_2025} catalog of black hole masses and spectral properties.

The XP spectrum is natively sampled along an observed frame grid of 343 pixels (Figure~\ref{fig:spec_overlay}). We then shift the spectrum to the rest frame, resampling the raw spectrum onto a rest-frame grid of 512 pixels ranging from 77 to 878 nm as shown in Figure~\ref{fig:stacked_spec}. 

\subsection{Inputs \& Data Pre-processing}
\label{subsec:ml_methods_preprocessing}
To prepare the XP spectrum for input to the network, we apply several pre-processing steps. 
We begin by correcting for the effects of interstellar dust extinction on the spectra using the CSFD dust map \citep{2023ApJ...958..118C}, a version of the SFD dust map corrected for cosmic infrared background contamination \citep{1998ApJ...500..525S}, in addition to the Schlafly and Finkbeiner correction factor \citep{2011ApJ...737..103S}. 
We then normalize the XP spectra to a uniform flux scale, testing a range of normalization choices, including both per-spectrum and global normalizations based on the full training set.
A global normalization, which rescales every spectrum by the same factors so that the minimum and maximum flux values across all training-set spectra map to 0 and 1, produces the best predictions on the validation set for our fiducial model.

After pre-processing, we employ a standard 70/15/15 training-validation-testing split. 
For the fiducial SDSS-matched sample, this results in a training and validation set of $25{,}135 + 5{,}386$ sources, and a test set of 5,387 sources used to evaluate model performance. 
We also take care to hold out objects with RM masses from the training set to ensure a fair comparison as presented in \S\ref{subsec:rm_comp}. 
We apply the same training-validation-testing split to produce our training labels from our matches to DESI.

The fiducial redshift model is trained on the XP spectrum in the observed frame with no additional scalar inputs: we find that including photometric information as inputs to the model does not improve over training on the spectrum alone (within seed-to-seed scatter). We discuss the results of testing other input configurations in \S\ref{subsec:results_redshifts}.
The fiducial property estimation model is trained on the XP spectrum converted to the rest frame with our XP-based redshifts $z_{\rm XP}$ and seven additional photometric and redshift inputs: Gaia $G$-band magnitude, three Gaia colors (BP--RP, $G$--RP, BP--$G$), the Gaia--WISE colors $G$--W1 and W1--W2, and $z_{\rm XP}$. These values are standardized by the mean and standard deviation over the training set.
Further, for every object in the labeled sample, the $z_{\rm XP}$ used for rest-framing and as an input is an out-of-fold prediction from the five-fold cross-validation of our redshift model (\S\ref{subsec:results_redshifts}) to ensure that no object is assigned a redshift from a model trained on it.

\subsection{Model Architecture}
\label{subsec:ml_methods_model_arch}
We adopt a transformer as our fiducial network architecture \citep{Vaswani2017}. Transformer neural networks utilize the “attention” mechanism to update the learned relevance of each element of the input sequence in relation to its neighboring elements. Previous studies show promise in using transformers to predict properties of stellar and galaxy spectra (e.g., \citealt{Leung2024,Parker2024}).

Our base model takes as input a batch of 64 spectra, each represented on the 512-pixel rest-frame wavelength grid with two channels: the normalized flux, and a binary coverage mask that marks missing pixels (from the observed-frame spectrum covering different parts of the common rest-frame grid depending on redshift). The input thereby has dimensions (64, 2, 512).

The input tensor is then passed to two convolutional layers, which implement BatchNorm input normalization, a ReLU activation function, and dropout to mitigate overfitting. These layers tokenize the spectrum, where each token is a 64-dimensional vector representation of a patch of 15 adjacent pixels. These pixels span 23 nm in the rest frame, with a 4-pixel offset between tokens, resulting in a total of 128 tokens per spectrum. A learned positional embedding is then added to each token, encoding its position along the wavelength grid. The binary coverage mask is likewise converted to the token dimension, marking tokens whose patch of spectrum contains no data, which are then ignored in the attention step. The encoder branch then acts via the attention mechanism to apply the context, attending to all other valid tokens. The encoded tokens are subsequently averaged into a single 64-dimensional vector, the pooled representation of the spectrum.

Next, the seven photometric and redshift features are appended to the pooled representation of the spectrum, and the resulting vector passed through one fully-connected hidden layer of 256 units shared by all target properties. All layers up to and including this hidden layer (the convolutional layers, positional embedding, transformer layers, pooling, and hidden layer) constitute the shared layers. Only the final linear readouts are specific to each target, which then produce the prediction for each property. We use a mean-squared error (MSE) loss on the standardized targets, $\mathcal{L} = \langle (\hat y_{\rm M} - y_{\rm M})^2 \rangle + w \sum_k \langle (\hat y_k - y_k)^2 \rangle_{\rm valid}$, where the first term is the black hole mass; the sum runs over the 13 auxiliary properties with a weight $w = 0.038$ each, and each average is taken over the objects in the batch with a valid label for that property.

The redshift network employs a similar transformer architecture and input vector dimension (128, 2, 343) as it is trained on the (normalized) observed-frame XP spectrum, and no scalar head for our fiducial model. We use a Huber loss function \citep{Huber1964}, which is quadratic for residuals below a given threshold and linear above, mitigating the effects of catastrophic outliers in training. We set the Huber threshold to $\delta = 0.1$ redshift standard deviations, which corresponds to $\Delta z\approx0.07$. 

We train both models with the AdamW optimizer \citep{Loshchilov2019}, halving the learning rate when the validation loss plateaus, and impose early stopping on training with 30 epochs of patience. To assess the robustness of our results, we train three models for each configuration with different random seeds: each seed sets the initialization of the network weights, batch ordering, and randomly selected training-validation-testing split, producing variations in the results at fixed hyperparameters. We report the mean of each performance metric (e.g., the root-mean-square error [RMSE] or outlier fraction) over the three seeds, each computed on that seed's held-out test set, and refer to the standard deviation of the specified metric across seeds as the seed-to-seed scatter. Because each seed uses a different random split, this is not equivalent to averaging the predictions of the three networks for each object (an ensemble), as most test objects belong to the test set of only one seed. Full details of the network configurations for the two fiducial (property estimation, redshift) models are described in Appendix~\S\ref{appendix:trained_model_conf}.

\subsection{Outputs and Multi-task Learning}
\label{subsec:ml_methods_multi_task_and_outputs}
Our fiducial model jointly predicts 14 properties, 13 direct spectral properties and $\mbh$. The spectral properties are: continuum luminosities at given rest frame wavelengths, $L_{1350}$, $L_{3000}$ and $L_{5100}$, and line fluxes, and FWHMs for the broad lines \ion{C}{4}, \ion{Mg}{2}, H$\beta$, and H$\alpha$ and the UV and optical equivalent widths of the Fe\,\textsc{ii} emission. We also predict the equivalent widths of the four broad lines with a separate network using the same architecture and configuration but with EWs as additional targets for a total of 18 properties; we use it only to produce the equivalent width results shown in Figures~\ref{fig:spec_props} and \ref{fig:mega_dots}.

We require the black hole mass to be available for all objects in the training sample to ensure a valid mass label (\S\ref{subsec:ml_methods_training_set}). Spectral properties are only available for objects with a valid label in the SDSS DR16Q properties catalog, which includes a property only when its redshifted wavelength falls within the fixed SDSS spectral range ($\approx$3600--10400\,\AA). Thus the number of labels varies by property as seen in Figure~\ref{fig:spec_props}, from $\approx$33,000 for \ion{Mg}{2} to $\approx$2,200 for H$\alpha$. We compute the loss only over the properties with a valid label.

The output properties are all converted to logarithmic form ($\log_{10}$), with the black hole mass and continuum luminosities already provided as such in the label catalog. We then normalize each property by its training set mean and standard deviation. To support learning from the entirety of the spectrum and mitigate discrepancies in label completeness, we implement multi-task learning \citep{Caruana1997}, in which a single network predicts all 14 targets jointly from the same shared layers. The shared layers therefore produce a single learned representation of each spectrum, and the loss consists of the sum of the losses for each property that has a valid label for that source. This is critical for learning properties such as those of H$\alpha$, which are only available for a small subset of the sources: the shared layers are trained by all targets, so the representation learned from well-labeled properties also informs the predictions of sparsely labeled ones.

\section{Results}
\label{sec:results}
\subsection{Redshift Inference}
\label{subsec:results_redshifts}
\begin{figure*}[t!]
    \centering
    \includegraphics[width=\textwidth]{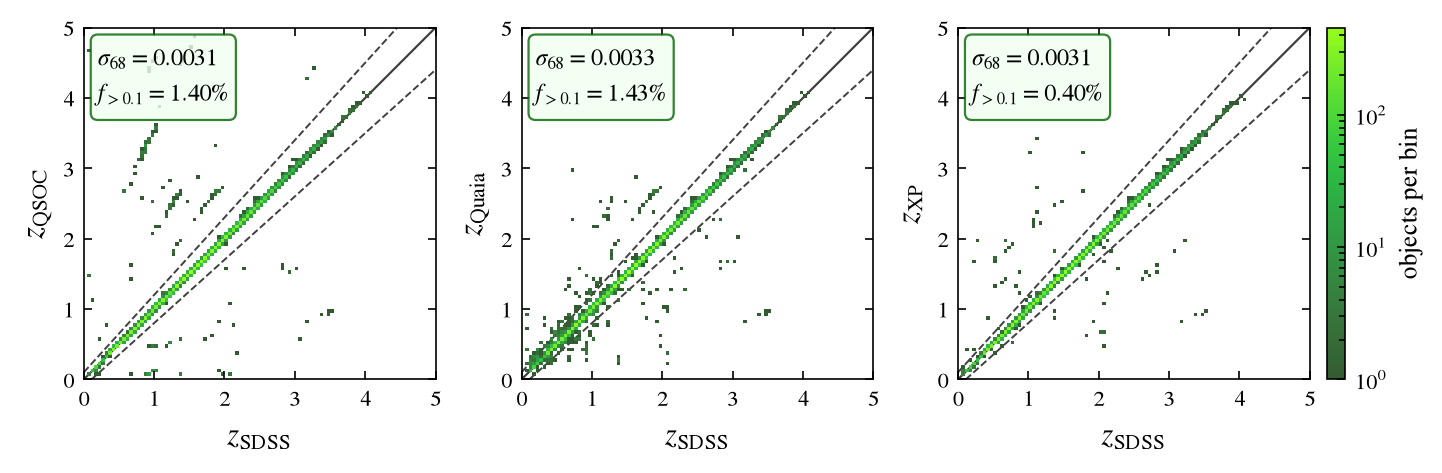}
    \caption{Predicted versus SDSS spectroscopic redshift on the held-out test set for three redshift estimators, evaluated on Quaia sources with an XP spectrum and SDSS redshift (\S\ref{subsec:ml_methods_training_set}). Left: $z_{\rm QSOC}$, the fiducial Gaia DR3 quasar catalog redshifts. Middle: $z_{\rm Quaia}$, the Quaia spectrophotometric redshifts ($k$NN trained on Gaia and WISE photometry, $z_{\rm QSOC}$, and dust reddening). Right: $z_{\rm XP}$, our fiducial model trained on the XP spectrum. $z_{\rm XP}$ is combined with $z_{\rm QSOC}$ according to Equation~(\ref{eq:combine}), adopting $z_{\rm QSOC}$ when the model and $z_{\rm QSOC}$ agree, to match the $z_{\rm QSOC}$ precision, and the model redshift on disagreement above a maximum residual threshold; the catalog $z_{\rm Quaia}$ already includes the same combination. Dashed lines mark the catastrophic-outlier threshold $|\Delta z| = 0.1$. We find that the XP-trained model gives a $3.6\times$ reduction in the catastrophic outlier fraction at the $|\Delta z| > 0.1$ level relative to $z_{\rm Quaia}$.}
    \label{fig:z_scatter}
\end{figure*}

\begin{deluxetable*}{lllcccc}
\tablecaption{Precision and accuracy statistics for redshift estimates against spectroscopic redshifts from the SDSS and DESI label catalogs, evaluated on the held-out test sets. We show our fiducial transformer-based model trained on the XP spectra. We compare this to both a transformer and $k$NN trained on the inputs used by the Quaia redshifts ($z_\mathrm{Gaia}$, Gaia and WISE photometry, $E(B-V)$) but for the same sample used for our fiducial model (``matched sample''); we also the Quaia and Gaia catalog redshifts. Our model and the re-trained Quaia redshifts are combined with the Gaia QSOC redshifts as described in Equation~(\ref{eq:combine}). The columns show $\sigma_{68}$, half the 16th--84th percentile range of $\Delta z$, and outlier fractions $f(|\Delta z|)$ at three thresholds.
\label{tab:z_stats}\label{tab:redshift 1}}
\tablewidth{0pt}
\tablehead{
\colhead{Label catalog} & \colhead{Model} & \colhead{$\sigma_{68}$} &
\colhead{$f(|\Delta z| > 0.01)$} & \colhead{$f(|\Delta z| > 0.1)$} & \colhead{$f(|\Delta z| > 0.2)$} \\
\colhead{} & \colhead{} & \colhead{} & \colhead{[\%]} & \colhead{[\%]} & \colhead{[\%]}}
\startdata
\textit{SDSS DR16Q} & \textbf{\boldmath $z_{\rm XP}$ (fiducial)} & \textbf{0.0031} & \textbf{2.4} & \textbf{0.4} & \textbf{0.3} \\
 & transformer on Quaia inputs (matched sample) & 0.0031 & 3.1 & 1.3 & 1.1 \\
train: 25,160 & $k$NN on Quaia inputs (matched sample) & 0.0032 & 4.2 & 1.1 & 0.7 \\
test: 5,392 & $z_{\rm Quaia}$ & 0.0033 & 5.8 & 1.4 & 0.7 \\
 & $z_{\rm QSOC}$& 0.0031 & 3.0 & 1.4 & 1.4 \\
\hline 
\textit{DESI DR1} & \textbf{\boldmath $z_{\rm XP}$ (fiducial)} & \textbf{0.0030} & \textbf{2.5} & \textbf{0.4} & \textbf{0.3} \\
 & transformer on Quaia inputs (matched sample) & 0.0030 & 3.3 & 1.5 & 1.2 \\
train: 20,583 & $k$NN on Quaia inputs (matched sample) & 0.0031 & 4.2 & 1.0 & 0.6 \\
test: 4,411 & $z_{\rm Quaia}$ & 0.0032 & 5.9 & 1.4 & 0.8 \\
 & $z_{\rm QSOC}$ & 0.0030 & 3.1 & 1.5 & 1.5 \\
\enddata
\end{deluxetable*}
We first present the results of our redshift estimation model. As described in \S\ref{subsec:ml_methods_training_set}, we predict SDSS spectroscopic redshifts with a training set consisting of Quaia sources with XP spectra cross-matched to SDSS quasars. We then evaluate our predictions against the SDSS redshifts on the held-out test sample.
Figure~\ref{fig:z_scatter} shows predicted redshifts against the SDSS spectroscopic redshift for three models: the Gaia DR3 quasar catalog redshifts $z_{\rm QSOC}$ (\S\ref{subsec:datasets_gaia_and_xp}), Quaia's $k$NN-based redshifts $z_{\rm Quaia}$ (\S\ref{subsec:datasets_Quaia}), and our predicted redshifts $z_{\rm XP}$ (\S\ref{subsec:methods_z_estimation}). We find that $z_{\rm XP}$ reduces the catastrophic outlier fraction to 0.4\%, down from $\sim$1.4\% for both $z_{\rm QSOC}$ and $z_{\rm Quaia}$, while maintaining Gaia's redshift precision. We also observe that our $z_{\rm XP}$ redshifts have lower scatter compared to $z_{\rm Quaia}$ at lower redshifts, and generally show fewer line misidentifications than both $z_{\rm QSOC}$ and $z_{\rm Quaia}$.

We expect the network to improve on $z_{\rm QSOC}$, despite employing the same XP spectra, because the two approaches use the spectra differently. The QSOC redshifts are produced from matching a given XP spectrum to a quasar spectrum template, so a spectrum that differs from the template, for example in its line strengths or continuum slope, or through the aforementioned ringing behavior due to the Gauss--Hermite basis of the XP spectra (\S\ref{subsec:datasets_gaia_and_xp}), can be matched at the incorrect redshift, aligning the wrong emission line with the template. Our transformer network instead learns the mapping from the XP spectrum to the source redshift directly from $\sim$25,000 real XP spectra with spectroscopic redshifts, including these artifacts and the diversity of quasar spectra. The transformer also learns a representation of the full spectrum, which can allow for redshift estimation from multiple features jointly rather than from a single line template. The improvement over $z_{\rm Quaia}$ has a different origin, as Quaia corrects $z_{\rm QSOC}$ with broad-band photometric information which only coarsely encodes redshifts, whereas the XP spectrum resolves the positions of the emission lines themselves.

We find that our transformer-based redshift model reduces the fraction of catastrophic outliers across the three thresholds ($|\Delta z|>0.01$, 0.1, and 0.2). We show accuracy and prediction metrics for our redshifts in Table~\ref{tab:redshift 1}. We find modest improvement at the 0.01 level and the most notable improvements for the higher outlier thresholds. For the model trained on SDSS DR16Q redshifts, we obtain outlier fractions of 0.40\% and 0.33\% for the $|\Delta z| >$ 0.1 and 0.2 thresholds, respectively. This represents a reduction in outlier fraction compared to $z_\mathrm{Quaia}$ of $3.6\times$ and $2.2\times$ for the $|\Delta z| > 0.1$ and 0.2 thresholds (from 1.43\% and 0.72\%). 
At the most precise threshold of 0.01, we obtain an outlier fraction of 2.4\%. At this threshold, $z_{\rm QSOC}$ outperforms $z_{\rm Quaia}$ significantly (3.0\% versus 5.8\%), and our network improves on $z_{\rm QSOC}$ by $1.3\times$. This improvement at the 0.01 level does not reflect a higher precision: by construction, $z_{\rm XP}$ adopts $z_{\rm QSOC}$ wherever the two agree, and the two have the same $\sigma_{68}$. Rather, it comes from objects for which $z_{\rm QSOC}$ fails catastrophically and our model recovers the redshift to better than 0.01. 

In order to understand the information driving these improvements, we also compare the fiducial model predictions to a reproduction of the Quaia catalog redshift methodology. In this bright regime, Quaia shows less improvement over the original Gaia redshifts than it does at the fainter end where most Quaia sources lie \citep{storey-fisher_quaia_2024}, so we re-train the Quaia $k$NN on our matched sample to ensure a fair comparison. For this reproduction, we use identical inputs and model as used to train the spectrophotometric estimation pipeline $k$NN: the Gaia QSOC redshift $z_{\rm QSOC}$, $G$-band magnitude, Gaia and WISE colors ($G$--W1, W1--W2, $G$--RP, BP--$G$, BP--RP), and Galactic reddening $E(B-V)$. The retrained $k$NN improves on the catalog $z_{\rm Quaia}$ at the 0.01 and 0.1 thresholds (4.2\% versus 5.8\% and 1.1\% versus 1.4\%), showing improvements from the bright, matched sample itself. However, the $k$NN reproduction still shows nearly three times the catastrophic outlier fraction of $z_{\rm XP}$ at the 0.1 threshold.
We also show the results of training a transformer (with architecture choices comparable to our fiducial redshift model) on the same inputs as the Quaia reproduction but without the XP spectrum, to isolate differences from the network architecture. 
We find that this model performs similarly to the $k$NN  but with a lower outlier fraction at the 0.01 threshold (3.1\% versus 4.2\%) and slightly worse performance at the 0.1 and 0.2 thresholds (1.3\% versus 1.1\% and 1.1\% versus 0.7\%, respectively).
This highlights that our improvements are primarily driven by the XP spectrum data, with a small contribution in precision from the tranformer archicture.

We also test redshift estimation with our fiducial redshift network (\S\ref{subsec:ml_methods_model_arch}) but including Gaia and WISE photometry ($G$, BP--RP, $G$--RP, BP--$G$, $G$--W1, W1--W2) in addition to the observed-frame XP spectrum, with the same scalar head approach used in the property estimation model (see \S\ref{subsec:ml_methods_model_arch}). Adding these photometric inputs does not reduce the outlier fractions: it leaves the fractions at the 0.1 and 0.2 thresholds unchanged (0.4\% and 0.3\%) and in fact slightly increases it at the 0.01 threshold (2.7\% versus 2.4\%), though this difference is comparable to the seed-to-seed scatter. This is somewhat surprising, as the WISE colors in particular helped the Quaia redshift pipeline to identify catastrophic failures of the Gaia QSOC estimates. We thus choose the XP-only model as our fiducial and plan to investigate this more in future work with Gaia DR4.

We evaluate our model trained on the DESI cross-matched sample to compare the choice of using DESI versus SDSS redshifts. We obtain very similar results to the SDSS labels, with 2.5\%, 0.36\%, and 0.32\% of our predictions over the $|\Delta z| > 0.01$, 0.1, and 0.2 thresholds, respectively. This represents a $2.3\times$, $3.9\times$, and $2.6\times$ reduction in the catastrophic outlier fraction compared to $z_{\rm Quaia}$ across thresholds in the held-out test set. The outlier fractions are very similar to those of the SDSS-trained model, but $z_{\rm Quaia}$ and $z_{\rm QSOC}$ have higher outlier fractions, increasing the relative improvement. This is sensible given that DESI and SDSS both provide much higher-quality redshifts than Gaia-based estimates, so the differences between the choice of training label are subdominant. In each case, we compare the predictions to truth values based on the chosen label, so we do not document a direct comparison of DESI versus SDSS redshifts (i.e., we never directly test the SDSS-trained model on DESI redshifts). Although we expect the DESI redshifts to improve over SDSS, the implications for this work are less apparent; we leave a detailed comparison of the relative merits of the DESI and SDSS redshifts for AGN property estimates for future work.

\subsection{Spectral Properties}
\label{subsec:results_spec_props}
\begin{figure*}[t!]
    \centering
    \includegraphics[width=\linewidth]{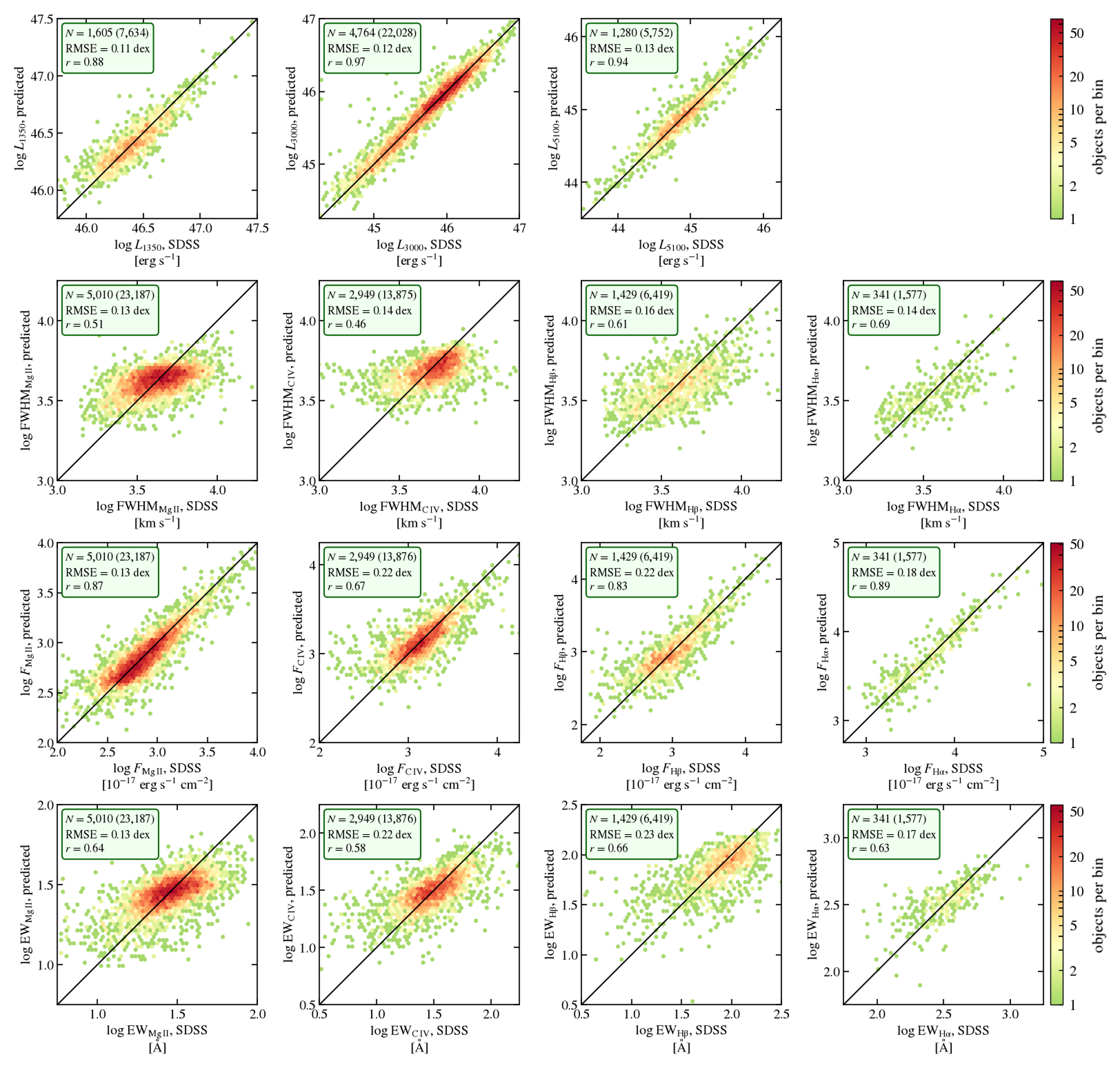}
    \caption{Predicted spectral properties compared to SDSS DR16Q property labels from single-epoch spectra. Each panel shows the subset of objects in the held-out test set with a valid label for the given property, with parenthetical counts for valid labels in the training set. Rows from top to bottom: continuum luminosities (at rest-frame 1350\,\AA, 3000\,\AA, and 5100\,\AA), full widths at half maximum, line fluxes, and equivalent widths. For the line properties, from left to right, we show the four key lines:  \ion{Mg}{2}, \ion{C}{4}, H$\beta$, and H$\alpha$. 
    Luminosities and fluxes are well-predicted whereas equivalent widths and FWHM are more challenging to predict, but some line-width information can be recovered from the XP spectrum, especially for the H$\alpha$ broad line.
    }
    \label{fig:spec_props}
\end{figure*}

We now show the results of our fiducial property prediction model. In Figure~\ref{fig:spec_props}, we show the model performance for the spectral properties: continuum luminosities, line fluxes, equivalent widths, and full widths at half maximum for the \ion{C}{4}, \ion{Mg}{2}, H$\beta$, and H$\alpha$ lines. We also predict iron equivalent widths which we discuss in \S\ref{subsec:results_desi_comp}. We show prediction results for sources with the given property available (but omit the Fe\,\textsc{ii} equivalent widths, which we predict only to contextualize the performance differences when training on the iron-corrected DESI $\mbh$). 
Broadly, we obtain the highest-accuracy predictions for luminosity and flux properties and lower accuracy on line-width properties, as expected for the resolution-limited XP spectrum. 

We find the lowest scatter for the continuum luminosities at 1350\,\AA, 3000\,\AA, and 5100\,\AA. We anticipate strong predictions of the continuum luminosities as they should be clearly interpretable from the spectrum when the wavelength is in the rest-frame window. 
For the FWHM, we observe that the predictions are compressed toward the mean, particularly for \ion{Mg}{2} and \ion{C}{4}, with a Pearson correlation coefficient compared to the training labels ranging from $r=0.46$--0.69 for the four lines. This is typical behavior for a machine learning model when the model is limited by the information available in the data, but we still find that some meaningful information is recovered.

We then consider the predictions for specific emission lines to better understand the spectral information content. Although available for the smallest subset of objects, the H$\alpha$ properties are the best predicted of the four lines. This is likely because H$\alpha$ is the strongest of the features, as shown in Figure~\ref{fig:stacked_spec}. This also provides an example of the utility of the multi-target approach: H$\alpha$ FWHM predictions from a model trained only on the subset of sources with H$\alpha$ measurements are poor, with an $r_\mathrm{Pearson}$ of 0.360 compared to the training labels. However, with joint prediction and N=2,197 valid labels for H$\alpha$ FWHM, the correlation strength increases nearly twofold to an $r_{\rm Pearson}$ of 0.642. This suggests that the model uses correlations with other spectral properties to refine the prediction and that more training data results in a more informative learned representation.

We conclude that the spectrum meaningfully improves the reconstruction and prediction capacity for spectral properties that subsequently inform the black hole mass, but that the information content of the XP spectra is limited for line-width properties like full widths at half maximum. In summary, we find that we can reliably estimate luminosity and flux properties from the XP spectra. Line-width property recovery is limited by the spectral resolution, but some information is still interpretable. This shows promise for black hole mass estimation, as discussed below.

\subsection{Black Hole Masses}
\label{subsec:results_mbh}

\begin{figure}[t!]
    \centering
    \includegraphics[width=\linewidth]{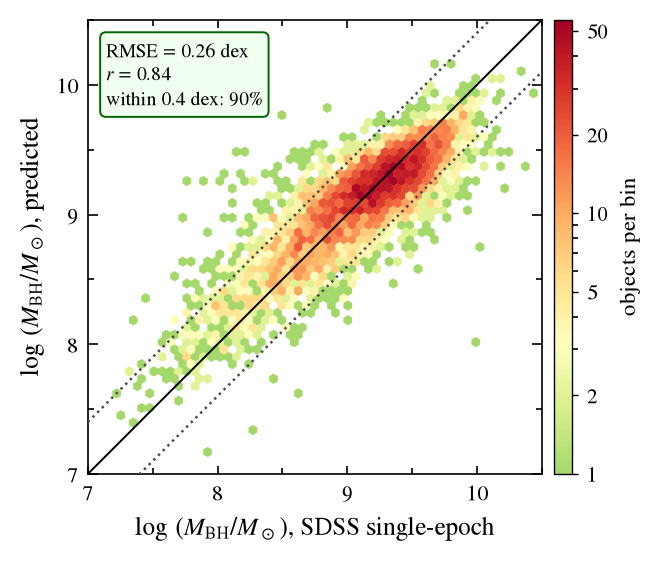}
    \caption{Predicted black hole mass from the fiducial model trained on Gaia XP spectra shifted to the rest frame with $z_{\rm XP}$ and with Gaia and WISE photometry as additional features,
    compared to single-epoch estimates from the SDSS DR16Q Quasar Properties catalog (used as training labels) on the held-out test set, shown for one training seed.  The RMSE is 0.26 dex, within the 0.4 dex  \citep{Shen2013TheMassOfQuasars,wu_catalog_2022} error margin for single-epoch estimates using calibrated radius-luminosity (R--L) scaling relations.
    }
    \label{fig:fiducial_mbh_pvt}
\end{figure}

We now present our $\mbh$ predictions (with labels from \S\ref{subsec:datasets_sdss_dr16q}) and their implications. Figure~\ref{fig:fiducial_mbh_pvt} shows our model-predicted black hole masses compared to the SDSS training labels on the held-out test subsample. 
We predict black hole masses to 0.260 dex RMSE and Pearson correlation coefficient $r=0.84$, with 90\% of predictions within 0.4 dex of the corresponding training label (as discussed in \S\ref{sec:methods_agn_props}, single-epoch virial masses carry systematic uncertainties with $\sim$0.4--0.5 dex scatter compared to RM measurements). 
Our results still show a slight bias toward the mean, which we expect for a machine learning model on data with limited information, although we observe a less severe effect than for \ion{Mg}{2} FWHM, for example.

\begin{figure*}[t!] 
\centering
    \includegraphics[width=\textwidth]{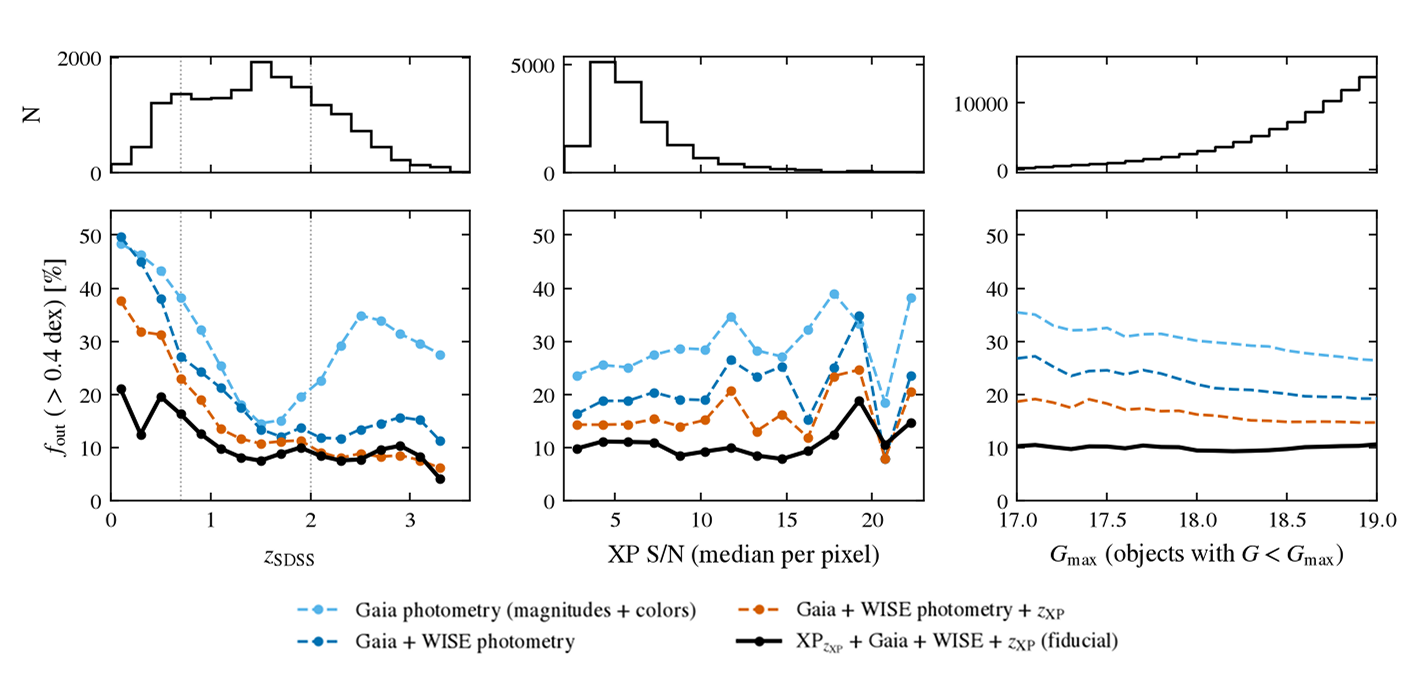}
    \caption{The outlier fraction of our black hole mass predictions as a function of properties: spectroscopic redshift $z_{\rm SDSS}$, signal-to-noise ratio (S/N) of the XP spectrum, and limiting magnitude $G_{\rm max}$ (sources with $G<G_{\rm max}$). Outliers are defined as $|\Delta \log \mbh| >$ 0.4 dex, motivated by the systematic error of single-epoch black hole mass measurements. We show our fiducial model (black), as well as models trained on other sets of features: Gaia photometry only (Gaia $G$ and BP--RP, $G$--RP, and BP--$G$, light blue), Gaia and WISE photometry (Gaia inputs and $G$--W1, W1--W2, dark blue), and Gaia and WISE photometry and source redshift (previous inputs and $z_{\rm XP}$, orange). The fiducial model trained on the XP spectrum generally results in lower outlier fractions. We show the number of sources in each bin or threshold in the top panel.
    }
    \label{fig:mbh_function_of}
\end{figure*}

We next examine how the accuracy of our black hole mass predictions depends on redshift, the S/N of the XP spectrum, and source brightness. For this comparison, we use the fraction of predictions that differ from the training labels by $|\Delta\log\mbh|>0.4$ dex, above the expected scatter from single-epoch virial mass estimates. Figure~\ref{fig:mbh_function_of} shows this outlier fraction as a function of spectroscopic redshift $z_{\rm SDSS}$, XP S/N, and limiting $G$ magnitude, for the fiducial model and for the models trained on the baseline feature sets.

The fiducial model outlier fraction is largely stable across redshift, S/N, and $G$-band magnitude. We observe a slight trend with true redshift ($z_{\rm SDSS}$), with the outlier fraction decreasing at higher redshifts. We may expect an improvement at higher S/N and for brighter objects, but we find a lack of improvement at higher S/N and brighter $G$-band magnitudes. This may result from our ML approach, wherein the model learns best where there are more objects, despite lower data quality; a comparison of our results against direct spectral fitting approaches will be important to confirm this. The models trained without the XP spectrum show higher outlier fractions across all three quantities, with stronger dependence on redshift; we compare the performance of our fiducial model with these other feature sets in detail in the following section.

\begin{deluxetable*}{lcccc}
\tabletypesize{\footnotesize}
\label{tab:outlier_stats}
\tablecaption{Accuracy and precision metrics for our black hole mass predictions, with respect to training labels (SDSS DR16Q single-epoch $\mbh$), for our fiducial model (bold) as well as models trained on other feature sets. For the models that take the XP spectrum as an input, the redshift used for rest-frame shifting is shown as a subscript; the same redshift is also passed as an additional input. The columns show the median of $|\Delta \log \mbh|$, the scatter $\sigma_{68}$ (half the width of the central 68\% interval of $\Delta \log \mbh$, as in Table~\ref{tab:z_stats}), the RMSE, and the outlier fraction $f(|\Delta \log \mbh| > 0.4)$, the percentage of test objects with $|\Delta \log \mbh| > 0.4$ dex, where $\Delta \log \mbh = \log M_{\rm BH,pred} - \log M_{\rm BH,SDSS}$.}
\tablewidth{0pt}
\tablehead{
\colhead{Model} &
\colhead{Median} &
\colhead{$\sigma_{68}$} &
\colhead{RMSE} &
\colhead{$f(|\Delta \log \mbh| > 0.4)$} \\
\colhead{} &
\colhead{[dex]} &
\colhead{[dex]} &
\colhead{[dex]} &
\colhead{[\%]}
}
\startdata 
Gaia $G$ + colors & 0.245 & 0.353 & 0.375 & 26.5 \\ 
Gaia $G$ + Gaia--WISE colors & 0.201 & 0.300 & 0.325 & 19.3 \\ 
Gaia + WISE + $z_{\rm XP}$ & 0.175 & 0.263 & 0.289 & 14.7 \\ 
\textbf{\boldmath XP$_{z_{\rm XP}}$ + Gaia + WISE + $z_{\rm XP}$ (fiducial)} & \textbf{0.153} & \textbf{0.233} & \textbf{0.260} & \textbf{10.6} \\ 
XP$_{z_{\rm SDSS}}$ + Gaia + WISE + $z_{\rm SDSS}$ & 0.152 & 0.230 & 0.254 & 10.3 \\
\enddata
\end{deluxetable*}

As a consistency check, we also compare our directly predicted black hole masses to those computed with the R--L relation with our predicted spectral properties as inputs. We confirm that our direct predictions are very consistent with those obtained from inputting spectral property estimates into the fiducial R--L relation (agreeing to median differences below 0.025 dex) for the H$\beta$, \ion{Mg}{2} and \ion{C}{4} estimators. However, we do find direct prediction to have lower scatter from the training labels than direct input into the R--L relation, which may be due to direct prediction combining information from multiple lines. 

\subsection{Comparison with Baseline Feature Sets}
\label{subsec:baseline_comp}

We investigate the role of various photometric and spectral inputs in driving our predictions for each predicted property. Considering the observational and physical correlations between photometry, redshifts, and AGN properties, we isolate the contribution from each input property by comparing the performance of our fiducial model to several physically motivated baseline feature sets: 
\begin{itemize}[itemsep=0.0cm,parsep=0.1cm]
    \item \textit{Gaia $G$-band magnitude and colors}: $G$, BP--RP, $G$--RP, BP--$G$
    \item \textit{Gaia and WISE magnitudes and colors}: $G$, BP--RP, $G$--RP, BP--$G$, $G$--W1, W1--W2 
    \item \textit{Gaia and WISE photometry and redshift}: $G$, BP--RP, $G$--RP, BP--$G$, $G$--W1, W1--W2 and $z_{\rm XP}$
    \item \textit{Gaia and WISE photometry, redshift, and spectrum}: $G$, BP--RP, $G$--RP, BP--$G$, $G$--W1, W1--W2, $z_{\rm XP}$, and $\rm XP_{\rm z_{\rm XP}}$ (XP spectrum shifted to the rest frame with $z_{\rm XP}$) (fiducial)
    \item \textit{Gaia and WISE photometry, spectroscopic redshift, and spectrum}: $G$, BP--RP, $G$--RP, BP--$G$, $G$--W1, W1--W2, $z_{\rm SDSS}$, and $\rm XP_{\rm z_{SDSS}}$ (XP spectrum shifted to the rest frame with $z_{\rm SDSS}$)
\end{itemize}
We note that all of the relevant magnitude information is encoded in the subset of magnitudes and colors chosen for each set, but we also test and confirm that training on the full set of magnitudes and colors results in predictions comparable within seed-to-seed scatter. 
We adopt the same base architecture as the fiducial property prediction model for models trained on other sets of features, but the scalar-only models only use the scalar head. 

\begin{figure*}[t!]
    \centering
    \includegraphics[width=\linewidth]{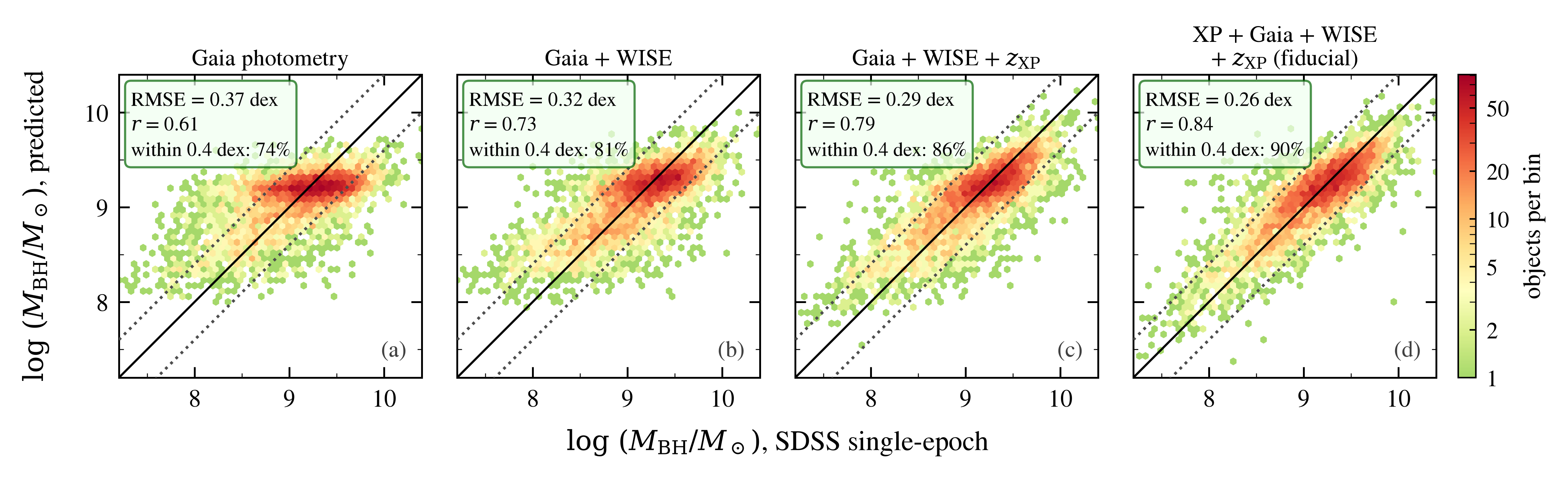}
    \caption{Predicted black hole masses for models trained on various sets of features, compared to SDSS single-epoch training labels on the held-out test sample, shown for one training seed. From left to right:
    (1) Gaia $G$-band magnitude and colors (``photometry'' hereafter): $G$, BP--RP, BP--$G$, $G$--RP; (2) Gaia photometry and Gaia--WISE colors ($G$--W1, W1--W2); 
    (3) Gaia and WISE photometry and XP redshift; and (4) the fiducial model trained on the XP spectrum rest frame shifted with $z_{\rm XP}$ as well as all of the features in (3). Spectral information improves black hole mass predictions, particularly at the low and high mass ends.}
    \label{fig:feats_comp_scatter}
\end{figure*}

We first investigate the relative information content of photometry, redshift, and features of the XP spectrum for black hole mass estimation. In Figure~\ref{fig:feats_comp_scatter}, we compare $\mbh$ predictions with our fiducial model to predictions from models trained on the sets of input features above. 
We find that prediction with the XP spectrum outperforms the photometric and redshift baselines.
For our photometry baselines, as expected, $\mbh$ cannot be inferred from Gaia photometry alone; however, we note that $\sim$$74\%$ of predictions are still within 0.4 dex thanks to broad correlations between observed magnitude, true luminosity, and $\mbh$. Including WISE photometry improves over Gaia photometry alone, reducing the RMSE from 0.375 to 0.325 dex. WISE infrared photometry traces dust heated by the AGN accretion disk, and the Gaia--WISE colors $G$--W1 and W1--W2 span the optical-to-IR shape of the quasar spectral energy distribution (SED), which encode spectral properties to improve prediction of the luminosity term.

Redshift is also interpretable from the spectrum, so we compare performance on feature sets with redshifts as an additional input: we compare training on the redshift alone and as an additional input alongside the spectrum to isolate the contribution from the redshift information encoded in the spectrum and the contribution from other spectral features. We find that adding $z_{\rm XP}$ further improves black hole mass prediction over photometric baselines, with a reduction in RMSE from 0.325 to 0.289 dex, and from 81\% to 85\% of predictions within 0.4 dex. Redshift is informative to $\mbh$ as the network can then recover reasonable luminosities from the combination of photometry and redshift. Further, the single-epoch $\mbh$ estimate scales as $M \propto L^{0.5} {\rm FWHM}^2$; despite the luminosities contributing a lower power, they vary much more across the sample (spanning around two orders of magnitude) compared to FWHMs, so the luminosity term is the primary contributor to the $\mbh$ prediction. 

Finally, we obtain the strongest predictions from adding the XP spectrum to these photometry and redshifts (our fiducial model), further reducing the RMSE from 0.289 to 0.260 dex. The remaining improvement comes from both the line-width (FWHM) term, which is not interpretable from photometry alone, and line strengths and continuum shape signatures.

In summary, as we add features, the RMSE decreases from 0.375 (Gaia photometry) to 0.325 (+WISE), 0.289 (+$z_{\rm XP}$) and 0.260 dex (+XP spectrum), while $r$ increases from 0.61 to 0.84 and the fraction of $>0.4$ dex outliers decreases from 26.5\% to 10.6\%, as is also visible in the reduced scatter about the 1:1 line.

\begin{figure*}[t!]
    \centering
    \includegraphics[width=\linewidth]{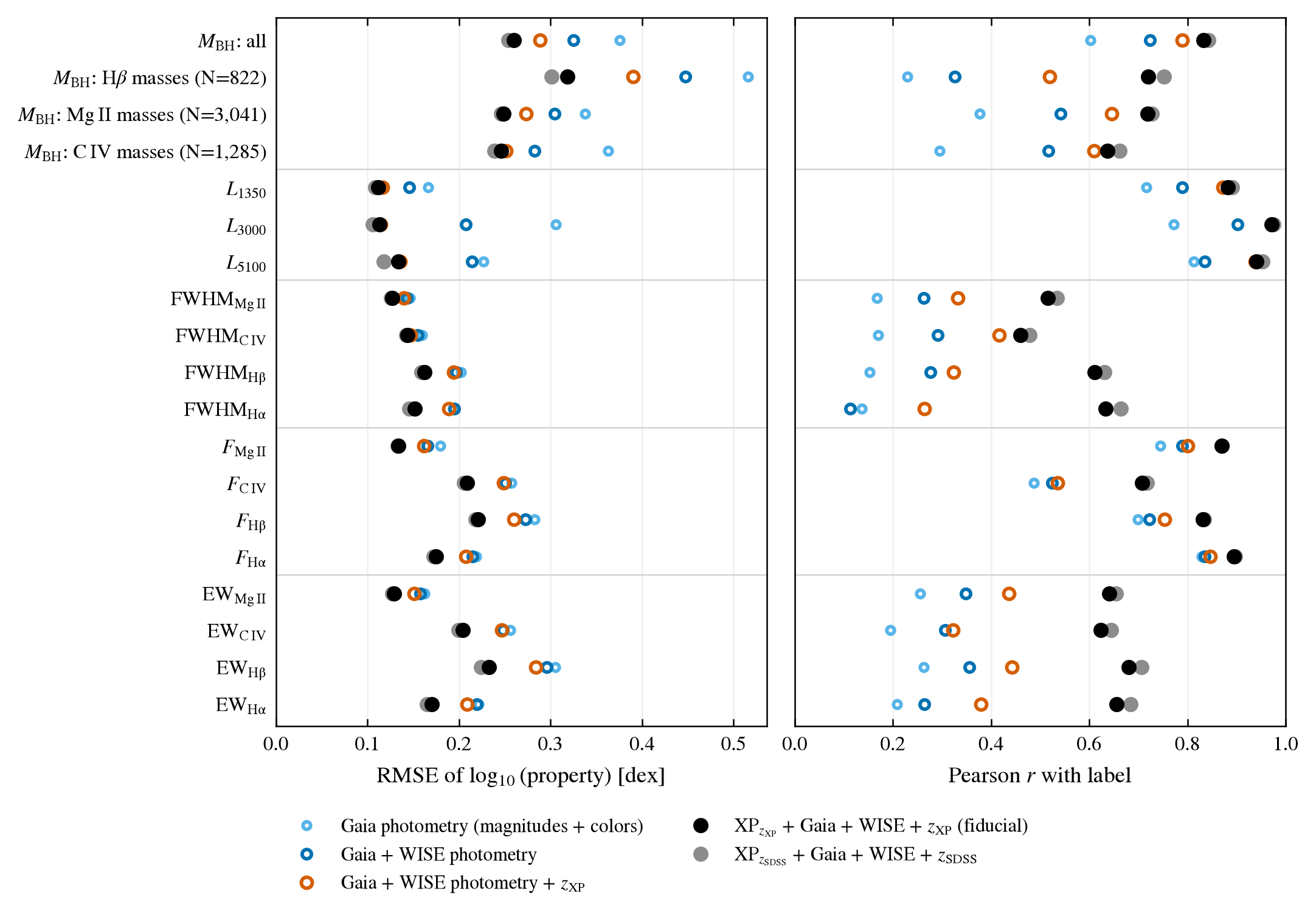}
    \caption{The RMSE values and Pearson correlation coefficients $r$ for all predicted properties, compared to labels from the SDSS DR16Q properties catalog on the held-out test set. We compare the performance of the fiducial model (black)
    and the same network 
    trained on other feature sets, as described in \S\ref{subsec:baseline_comp}.
     The black hole mass is predicted from the fiducial catalog column, where the fiducial prediction is assigned based on the redshift of the object, but we also divide our predictions by the emission line used to produce the fiducial label. For most properties, including the XP spectrum improves the prediction compared to photometry and redshift features alone.
    }
    \label{fig:mega_dots}
\end{figure*}

In Figure~\ref{fig:mega_dots}, we show the fiducial model prediction in comparison to models trained on these baseline feature sets for key predicted properties. We compare the RMSE and Pearson correlation coefficient $r$ with the labels on the held-out test set; since the RMSE value depends on the range of each property, $r$ allows a more direct comparison across properties, with values approaching 1 indicating predictions that closely track the labels. 

We find that photometry alone partially recovers the continuum luminosities ($r$$\sim$0.7--0.9), but not the line properties ($r$$\lesssim$0.3). Adding WISE photometry generally improves over Gaia photometry alone. We then find that the network trained on photometry and the redshift primarily improves the luminosity prediction, with the redshift contributing the information necessary to properly identify the location along the continuum. For fluxes and equivalent widths, the addition of redshift information improves only marginally over photometry alone, but the addition of the XP spectrum significantly improves accuracy and correlation metrics over these baselines, with Pearson correlation increasing by a factor of two over the leading photometric baselines for EWs and FWHMs. We also include the prediction produced from true spectroscopic redshifts $z_{\rm SDSS}$ as inputs and for rest-frame-shifting (available for our matched labeled subset only), which allows us to quantify the error in our estimate arising from incorrect redshifts. We find that using the spectroscopic redshifts improves the predictions only slightly over our XP-based predictions.

Within the individual properties, line widths show the clearest differences from the addition of spectral information. We find that the H$\alpha$ FWHM predictions are most significantly improved from including the spectrum, indicating physically meaningful information encoded in the line widths. In contrast, we find only marginal improvement in the RMSE of the FWHM predictions for \ion{C}{4} with respect to estimates from training on photometry and redshift only, which suggests that they may be limited by spectral resolution. The H$\beta$ FWHM prediction also shows significant improvements with the spectrum, which may explain why the $\mbh$ estimates obtained from H$\beta$ as the fiducial line show the most significant improvement with the addition of the spectrum (\S\ref{subsec:results_mbh}).
In summary, this comparison highlights that the spectrum contributes large gains across predicted properties.

We finally investigate the role of emission features in the XP spectrum in informing the model predictions with a line ablation test. We mask out rest-frame pixels within $\pm10{,}000\,{\rm km\,s^{-1}}$ of the \ion{C}{4}, \ion{Mg}{2}, H$\beta$, and H$\alpha$ line centers, after shifting each spectrum to the rest frame with $z_{\rm XP}$, and re-train the network, with other inputs and settings the same as the fiducial model. As a control, we re-train after masking a comparably sized section of the continuum to estimate the expected change from the smaller data vector. Masking the lines increases the $\mbh$ RMSE from 0.260 to 0.277\,dex, compared to 0.289 dex for the network without the spectrum (photometry and $z_{\rm XP}$ only), while masking the continuum leaves it unchanged. The results of this test are shown in Figure~\ref{fig:mega_heatmap} (Appendix~\ref{appendix:mega_heatmap}). We find that masking the emission lines degrades the line-width predictions, with the H$\alpha$ and H$\beta$ FWHM RMSEs increasing by 17\% and 10\% relative to the control, while the continuum luminosity predictions are unaffected. We compare applying a mask using both $z_{\rm XP}$ and $z_{\rm SDSS}$ to mitigate potential line information leakage from significant redshift errors in our predicted redshifts. Repeating the test with both the rest frame and the mask set by the spectroscopic redshift, $z_{\rm SDSS}$, we find the same or slightly smaller degradations ($\mbh$ RMSE +5.5\%; H$\alpha$ and H$\beta$ FWHM +13\% and +9\%, relative to a model shifted to the rest frame with $z_{\rm SDSS}$), resolving the concern of confounding from line leakage. Further, in an additional test of the mask width, we find that doubling the masked windows to $\pm20{,}000\,{\rm km\,s^{-1}}$ to account for the low resolution of the XP spectra changes these degradations by at most two percentage points. These tests show that the regions around the emission lines appear to carry information used in line width and flux estimation.

\subsection{Comparison to Reverberation Mapping Measurements}
\label{subsec:rm_comp}

We compare our model estimates to a sample of reverberation mapping measurements. Given the high cost of these observations, they are significantly scarcer than single-epoch measurements; we identify a sample of N=20 measurements for our Quaia sources with XP spectra from the SDSS-RM \citep{Shen2024} and OzDES \citep{mcdougall_OzDES_2026} reverberation mapping campaigns.

\begin{figure}[t]
    \centering
    \includegraphics[width=0.9\linewidth]{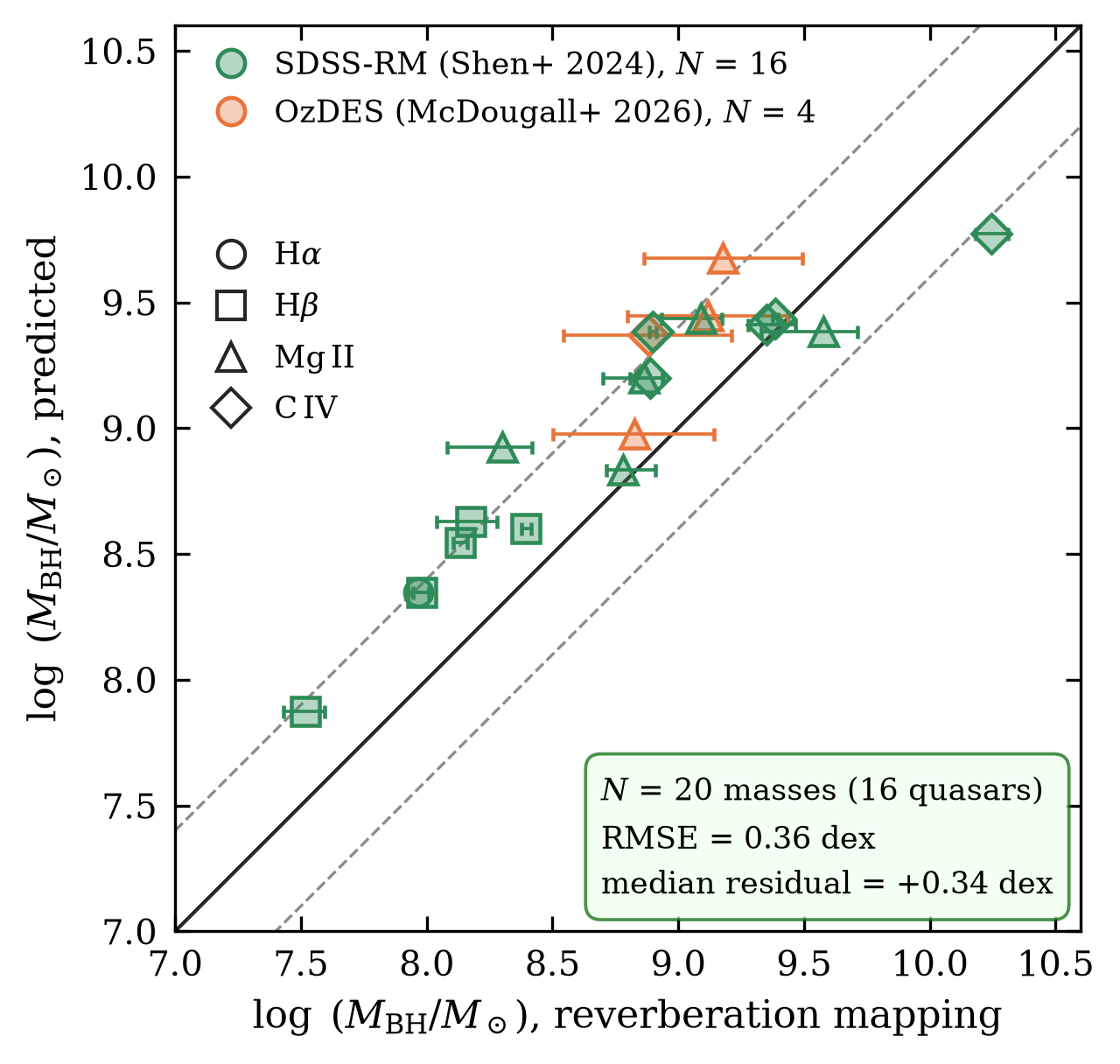}
    \caption{Model-predicted black hole masses versus SDSS and OzDES reverberation mapping masses for Quaia objects with XP spectra: 16 lag measurements from the SDSS-RM campaign \citep{Shen2024} for 12 individual sources, and 4 measurements from OzDES \citep{mcdougall_OzDES_2026}. The emission line used for lag measurement is designated by distinct shapes. 
    }
    \label{fig:RM_comp}
\end{figure}

In Figure~\ref{fig:RM_comp}, we show our model-predicted black hole masses versus SDSS and OzDES reverberation mapping masses for Quaia objects with XP spectra: 16 lag measurements from the SDSS-RM campaign \citep{Shen2024} for 12 individual sources, and 4 measurements from the Australian Dark Energy Survey (OzDES) reverberation campaign \citep{mcdougall_OzDES_2026}. Four sources in the SDSS sample have two measurements with lags measured from two different emission lines \citep{Shen2024}. We find an RMSE of 0.36 dex for our fiducial predictions against reverberation mapping direct measurements from the OzDES~\citep{mcdougall_OzDES_2026} and SDSS-RM \citep{Shen2024} campaigns, comparable to that of SDSS single-epoch predictions available for the 12 quasars with SDSS-RM measurements. The OzDES measurement uncertainties are larger due to sparser observations (fewer repeat visits) of fainter and higher-redshift sources \citep{mcdougall_OzDES_2026}. We also indicate the emission line used to produce the lag measurement and include the error on the lag measurements as horizontal error bars.

We find that the scatter between our predictions and the reverberation mapping masses (0.36 dex RMSE) is somewhat higher than the scatter between our predictions and the single-epoch labels (0.26 dex RMSE): this is likely because the predictions combine the uncertainties of the single-epoch estimators on which the model was trained with additional model error. That said, the increase in scatter is only moderate, indicating that the comparison is dominated by the single-epoch offsets rather than by the model scatter. We also find the offset to be systematic, with a median residual of $+0.34$ dex from the reverberation mapping measurements, indicating that the model consistently predicts a higher $\mbh$ than the reverberation mapping masses. 

We additionally test the systematic offset of the SDSS single-epoch predictions from \S\ref{subsec:datasets_sdss_dr16q} against reverberation mapping on the 16 SDSS-RM lag measurements which have both a prediction and a single-epoch label (\S\ref{subsec:ml_methods_training_set}). On these matched sources, our predictions are consistent with the single-epoch estimates, to 0.20 dex RMSE with a median residual of +0.06 dex. The single-epoch estimates show 0.36 dex RMSE and median residual of +0.26 dex from the RM masses, compared to 0.36 dex and +0.34 dex for our predictions. This highlights that the network performs comparably to the high-resolution single-epoch predictions against RM masses on matched sources. 

\subsection{Derived Properties}

\begin{figure}
    \centering
    \includegraphics[width=\linewidth]{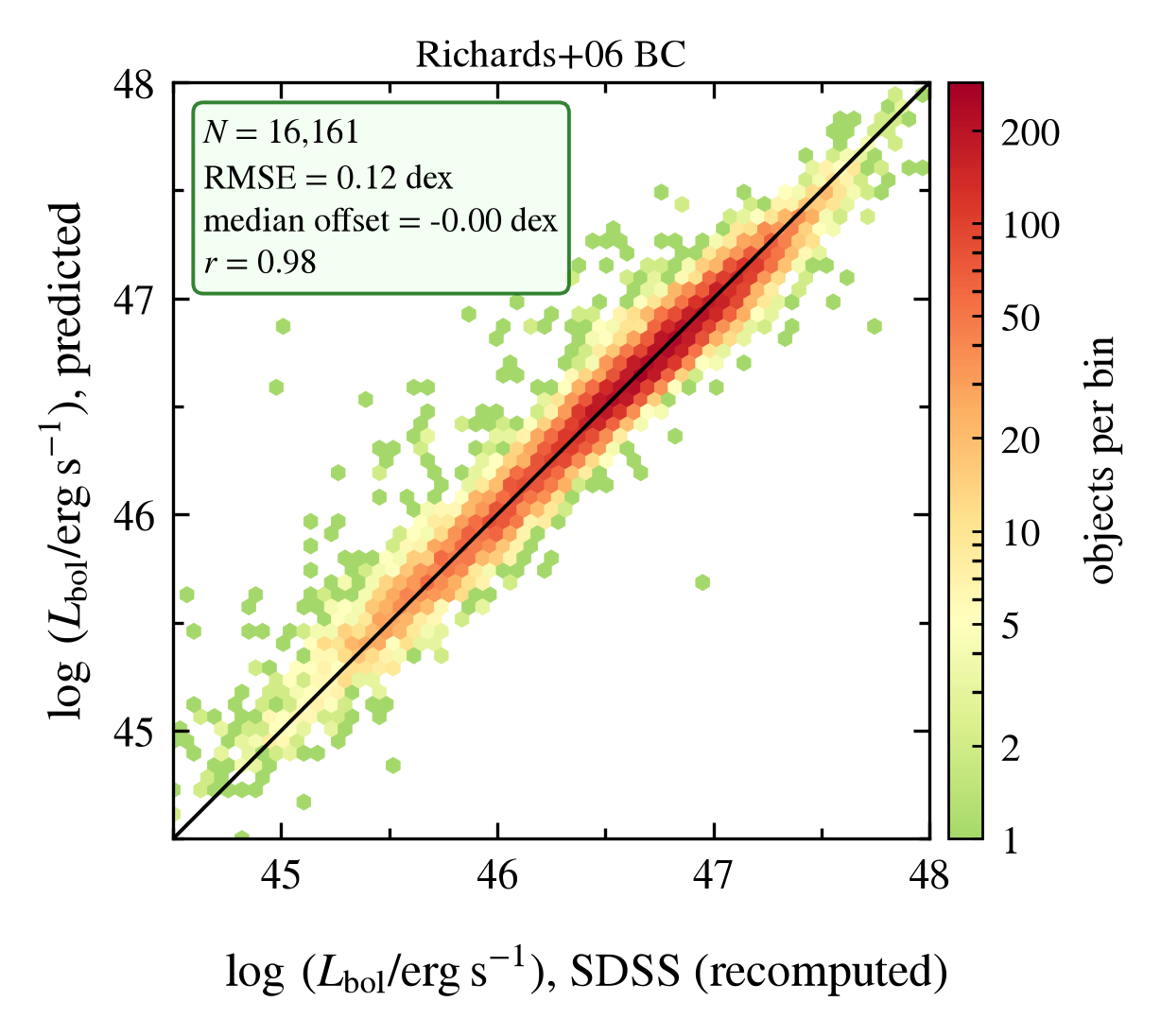}
    \caption{Bolometric luminosity derived from the continuum luminosity predicted with our fiducial model, compared to bolometric luminosities computed in the same way from the SDSS DR16Q catalog properties, for the held-out test set. We adopt the recipe described in \S\ref{subsec:methods_lum_spec_props}, prioritizing $L_{3000}$ with BC $=5.15$ when available and $L_{5100}$ with BC $=9.26$ or $L_{1350}$ with BC $=3.81$ otherwise.}    
    \label{fig:l_bol}
\end{figure}

\label{subsec:derived_props}
We compute bolometric luminosities, Eddington ratios, and dimensionless accretion rates from the predicted spectral properties, as defined in \S\ref{sec:methods_agn_props}. 

In Figure~\ref{fig:l_bol}, we show our bolometric luminosity predictions $L_{\rm bol}$ compared to the SDSS catalog labels. We use the appropriate continuum luminosity and bolometric correction factor, prioritizing $L_{3000}$ with BC $=5.15$, following the \citet{wu_catalog_2022} recipe described in \S\ref{subsec:methods_lum_spec_props}. We find that our predicted bolometric luminosities agree with the labels to an RMSE of 0.12 dex and $r=0.97$, which carries the precision of our predicted continuum luminosities.

We then compute the Eddington ratio from our predicted $\mbh$ and bolometric luminosities. 
We obtain a median value of $\lambda_{\rm Edd} = 0.217$, within literature ranges for optically verified Type 1 quasars \citep{KellyShen2013Demographics,arevalo_optical_2023}. Our predictions agree with Eddington ratios computed from the SDSS single-epoch label values to an RMSE of 0.26 dex, largely reflecting the scatter in $\mbh$.

For the dimensionless accretion rate parameter $\mathcal{\dot{M}}$, which depends on the continuum luminosity at 5100\,\AA\ and $\mbh$, we obtain a median $\mathcal{\dot{M}}$ of 0.45 for sources with valid $L_{5100}$ labels (choosing the standard value of $\cos i = 3/4$ for Type 1 AGN).
This is consistent with sub-Eddington accretion \citep{2016ApJ...825..126D}. Our $\mathcal{\dot{M}}$ predictions agree to 0.59 dex RMSE with $\mathcal{\dot{M}}$ computed from the labels for the 1,280 test objects with a valid $L_{5100}$ label. This scatter is significantly larger than that of the Eddington ratio as $\mathcal{\dot{M}}\propto L_{5100}^{3/2}\,\mbh^{-2}$, so the uncertainty in $\mbh$ enters twice, whereas $\lambda_{\rm Edd}\propto L_{3000}/\mbh$.

While these physical AGN properties carry moderate uncertainties, they may still be sufficient for certain analyses, and show promise for estimates from low-resolution spectra. 

\subsection{Comparison to DESI Black Hole Mass Labels}
\label{subsec:results_desi_comp}

\begin{figure}[t!]
    \centering
    \includegraphics[width=0.8\linewidth]{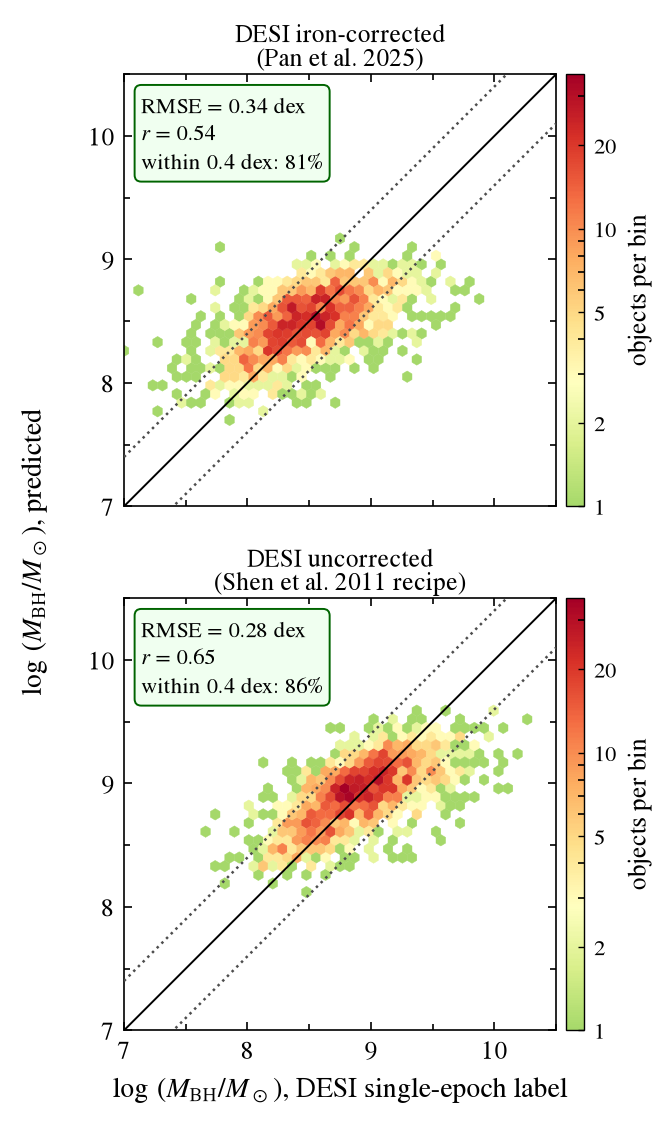}
    \caption{Evaluation of the predicted black hole masses trained using labels from DESI single-epoch estimates, compared to those labels. Top panel: predicted versus label $\mbh$ on the held-out test set with the fiducial model trained on the DESI iron-corrected masses from \cite{pan_iron-corrected_2025}. Bottom panel: uncorrected masses provided in the DESI catalog (produced from DASpec spectral properties and the \cite{Shen2011-lm} estimator). The fiducial model performs worse when trained on the iron-corrected masses, highlighting difficulties in reconstructing the Fe\,\textsc{ii} features from the XP spectrum.}
    \label{fig:desi}
\end{figure}

In addition to the fiducial SDSS catalog (\S\ref{subsec:datasets_sdss_dr16q}), we explore the effect of using DESI data as our training labels. As discussed in \S\ref{desi_dr1}, DESI observes a large sample of AGN with higher resolution spectra ($R\sim2000$--$5000$) than that of SDSS ($R\sim1500$--$2600$). \cite{pan_iron-corrected_2025} add a correction term to the virial estimator to improve the single-epoch estimates by accounting for iron emission throughout the AGN spectrum, which was not implemented in the SDSS DR16Q property catalog. 

To isolate the effect of this correction, we train our fiducial network on two sets of labels for the same objects: the iron-corrected masses, and the uncorrected masses provided in the same catalog, computed from the DASpec spectral properties with the \citet{Shen2011-lm} R--L relation. Figure~\ref{fig:desi} compares the predictions of the two networks with their respective labels. Trained on the iron-corrected masses (Figure~\ref{fig:desi}, top panel), the network reaches an RMSE of 0.34 dex, compared to 0.26 dex for our fiducial model trained on SDSS labels. Trained on the uncorrected masses for the same objects (bottom panel), it reaches 0.28 dex, so the iron correction accounts for most of the difference. This is consistent with our predictions of the iron emission itself, which are the weakest of all our targets ($r=0.42$ and 0.50 for the UV and optical Fe\,\textsc{ii} equivalent widths): the iron properties are challenging to interpret from the XP spectrum. Given the importance of the iron correction found by \cite{pan_iron-corrected_2025}, this poses a challenge for black hole mass estimates from low-resolution spectra.

There is still a small remaining difference between the networks trained on the uncorrected DESI masses (0.28 dex) and on the SDSS masses (0.26 dex). One difference between the samples is that the DESI $\mbh$ catalog spans a more restricted redshift range (\S\ref{desi_dr1}), resulting in a narrower range of $\mbh$, and provides fewer matches to the Quaia XP sample. To control for these effects, we isolate the effect of the training labels alone by restricting to the $N=7{,}701$ objects with black hole mass labels from both SDSS and DESI. On this subsample, the model trained on SDSS labels performs within the seed-to-seed scatter of the model trained on the DESI uncorrected masses, indicating that the remaining difference comes from the smaller and more restricted DESI training set rather than from the labels themselves.

We ultimately adopt the SDSS DR16Q catalog as our fiducial training catalog, as it spans a broader redshift range and enables a larger training set with a greater number of matches to the Quaia XP sample. DESI-based estimates will likely expand and improve with the release of full $\mbh$ catalogs, which we plan to incorporate in future work.

\section{Discussion and Future Outlook}
\label{sec:discussion}
In this work we have applied transformer-based neural networks to learn AGN properties from low-resolution spectra, using sources in the Quaia quasar catalog with XP spectra from Gaia DR3, and training on property measurements from higher-resolution single-epoch spectra from SDSS and DESI. We find that we can recover AGN and spectral properties from the XP spectra. Our XP-based redshifts reduce the fraction of catastrophic outliers ($|\Delta z|>0.1$) by $\sim$3.5$\times$ compared to Gaia redshifts; we also accurately recover continuum luminosities and line fluxes, and recover some line width information although limited by spectral resolution. We then predict black hole masses with a scatter of 0.26 dex compared to SDSS single-epoch estimates, reduced from 0.29 dex with photometry and our XP-based redshifts, highlighting the additional information content from the XP spectrum. Against 20 reverberation mapping masses, we obtain 0.36 dex RMSE with a $+0.34$ dex median residual, consistent with the single-epoch labels as well as the $\sim$0.4--0.5 dex systematic uncertainty of single-epoch estimators.

We will explore a variety of expansions to our current methods in future investigations.
Our model does not currently produce uncertainties for its predictions; in future iterations, we will prioritize uncertainty estimation, for instance via a Bayesian neural network as used in recent ML-based analyses for spectral property inference~\citep{MacKay1992, PerreaultLevasseur2017, LeungBovy2019, Leung2024}.
We also intend to explore combining the information from multiple broad lines: although we predict $\mbh$ from R--L based labels, these estimates are produced from a single emission line per object. Our pipeline could combine information from multiple lines to further improve the prediction, which is not currently represented in our results given the single-line labels. We will also explore learning directly from RM masses, particularly with Gaia DR4 potentially providing XP spectra for fainter reverberation-mapped sources.

In this analysis, we opt to use a machine learning approach to AGN property inference, which directly predicts properties fit from higher-resolution spectra rather than fitting the low-resolution spectra themselves. For the redshift estimation, our fiducial transformer model is trained only on the XP spectrum with no additional inputs; this thus implies that the improvement over the Gaia QSOC redshifts, which rely on simulated template fitting to the XP spectra, comes from the model itself. This is somewhat surprising, as Quaia found that including WISE information was crucial to improving redshift outliers; this finding bears more detailed exploration.
More broadly, machine learning approaches generally show poor performance in regions of parameter space with smaller amounts of training data, such as brighter and higher-S/N sources, and indeed we do not see improvement in these regimes; future work could explore ML techniques that excel with sparse and non-representative data. In this work, we chose to train on the calibrated flux spectra, but we could have learned directly from the BP/RP coefficients using our ML approach. We will explore this potential alternative (which could allow us to mitigate noise issues in the calibrated spectrum, but may also come at the expense of reduced interpretability) in future work.

Alternatively, direct spectral fitting or forward modeling approaches can be used to estimate spectral properties from low-resolution spectra. \cite{chaves-montero_black_2022} find that direct spectral fitting is biased for the miniJPAS photospectra and thereby apply a forward modeling approach, which results in black hole mass estimates with 0.07--0.4 dex scatter compared to single-epoch estimators, consistent with our 0.26 dex scatter. We also note that the miniJPAS analysis assumes spectroscopic redshifts for their sources, while we rely on redshift estimates also derived from the low-resolution spectrum, though we quantify that the information loss from this is small. Efforts are also underway to estimate black hole masses from the XP spectra for Gaia AGN, using spectral fitting to the H$\alpha$ and H$\beta$ broad lines \citep{das_in_prep}. This is complementary to our approach, particularly given our demonstrated limitations with inferring line-width properties as well as uncertainty estimation, and presents an opportunity to directly compare the methods.

Black hole masses and other property measurements for Quaia quasars will provide a basis for AGN and cosmology studies, providing a large, all-sky AGN sample with strong cross-survey synergies.
For example, recent studies highlight compelling correlations between AGN properties such as the black hole mass and accretion rate and their optical variability \citep{MacLeod2010, arevalo_optical_2023, tarrant_agn_2025}. With the Legacy Survey of Space and Time (LSST) now underway, dramatic increases in coverage for time-domain observations will significantly enrich the time-domain data landscape \citep{Ivezic2019, vera_c_rubin_observatory_team_rtn-095_2025}. Modeling optical variability as a damped random walk process, we can measure the characteristic variability timescale, $\tau$, with multiple observations over a sufficiently long time baseline. The Rubin Wide-Fast-Deep survey will provide light curves of sufficient quality with its 10-year survey baseline in six wavelength filters, 30-second exposures, and few-day cadence for repeat visits. As an all-sky sample that covers the southern sky missing from other large quasar datasets such as DESI and SDSS, Quaia provides a foundation for quasar variability studies with LSST time-domain synergies and expanded XP property measurements.

Correlations between AGN positions and gravitational waves could also indicate contributions from the AGN formation channel for binary black hole mergers, and accurate bolometric luminosities are important for characterizing the completeness of the AGN sample.
For instance, \cite{veronesi_constraining_2025} explore this in Quaia, and improvements in the bolometric luminosity estimates as well as black hole mass estimates could support more sophisticated future studies.
AGN could also be incorporated into dark siren analyses to jointly constrain cosmic evolution and the AGN formation channel \citep{Gair_2023}; the improved AGN redshifts from the XP spectra would be important for maximal constraining power for such an analysis, and improved black hole masses could enable source weighting.
Finally, black hole masses for this all-sky sample could support the interpretation of host objects for electromagnetic counterparts to gravitational wave detections \citep{Graham_2020}.

Quaia has enabled a range of cosmological analyses \citep{alonso_quaia_lensing_2023, Fabbian2026}, but all have relied on projected statistics, as the catastrophic redshift failures limit the 3D information. 
Given the significant improvements in the redshift accuracy from our transformer-based approach, this work (in addition to improvements from Gaia DR4 and other datasets) could enable more precise cosmological measurements and even 3D analyses.
Our AGN property estimates could also be useful for analyses of quasar physics based on spatial clustering; for instance, \citet{shiferaw_in_prep} study the redshift and luminosity dependence of clustering in Quaia, which encodes information on the cosmic evolution of AGN.
Incorporating black hole masses into such an analysis could further elucidate the connection between quasars, their dark matter halos, and the cosmic environment.

AGN property estimates across a broad quasar sample also enable studies of the imprint of their gaseous outflows on the cosmic microwave background. The thermal Sunyaev--Zel'dovich (tSZ) effect is one such probe: spectral distortion of CMB photons from inverse Compton scattering from thermally excited electrons leaves a redshift-independent observable signature of interactions with ionized gas particles that allows us to trace the influence of AGN outflows across cosmic time \citep{Sunyaev1972, Chatterjee_2007, ruan_detection_2015, Crichton2016, 2019MNRAS.490.2315H}. 
Studies of the quasar tSZ effect employ cross-correlations between quasar catalogs and the CMB; for instance, \cite{2019MNRAS.490.2315H} leverage a sample of $N\approx109{,}000$ radio-quiet quasars spanning $0.3 < z < 3.5$ and multi-wavelength CMB maps to constrain environmental effects of AGN feedback. 
With a similarly broad redshift range, future iterations of Quaia could enable a tSZ analysis in black hole mass bins, providing a test of AGN feedback efficiency over cosmic time.

This analysis, based on Gaia DR3, serves as a precursor study for AGN property estimation with Gaia Data Release 4 (DR4). XP spectra were only available in DR3 for the brightest sources to maximize signal-to-noise, but all valid XP spectra are now available in DR4 up to the instrument detection limit of $G\approx20.7$ \citep{gaia_dr4_overview_2026, gaia_dr4_xpsp_2026}. These additional XP spectra represent an approximately twofold increase in the number of visits per source, resulting in a $\sim$$1.4\times$ increase in mean spectral precision. Time-domain products such as the multi-epoch XP spectra and epoch photometry taken over the 66-month survey baseline may enable further improvements, such as taking into account variability and potentially even estimating lag information \citep{montegriffo_gaia_2023, gaia_dr4_overview_2026, gaia_dr4_xpsp_2026}. 

\section{Conclusions}
\label{sec:conclusions}
In this work, we have applied a machine learning approach to learn spectral and AGN properties from low-resolution Gaia XP spectra for bright quasars in the Quaia catalog ($G\lesssim19$). We use transformer neural networks, which apply an attention mechanism on spectral tokens, trained on single-epoch property measurements from SDSS, as well as a comparison to DESI. A first network predicts redshifts from the observed-frame XP spectrum alone; a second network predicts continuum and emission line properties and black hole masses from the XP spectrum (shifted to the rest frame with our $z_{\rm XP}$ redshifts and with photometry from Gaia and WISE and $z_{\rm XP}$ as additional inputs). We then investigate the information content in the photometry and spectrum for AGN properties by comparing our fiducial model to models trained on photometry and redshifts alone. 
Our primary conclusions are as follows: 

\begin{enumerate}
 \item Our redshift estimation model trained on the XP spectra achieves high redshift accuracy, with a catastrophic outlier fraction ($|\Delta z|>0.1$) of 0.4\%, a reduction of $\sim$3.5$\times$ compared to both the template-based Gaia redshifts and the $k$NN-based Quaia estimates. This demonstrates potential for improved redshift estimates for the full Quaia catalog with Gaia DR4's release of XP spectra for all sources and over the full survey baseline.  
\item Our AGN property estimation model accurately predicts continuum luminosities and line fluxes for the lines we consider, \ion{Mg}{2}, \ion{C}{4}, H$\beta$, H$\alpha$. While the information content of the XP spectrum is more limited for the line-width properties (full widths at half maximum and equivalent widths), the model still recovers some information, particularly for the H$\alpha$ and H$\beta$ broad lines.

\item We predict black hole masses with a scatter of 0.26 dex RMSE from the SDSS DR16Q single-epoch estimates used as training labels. We find that the predictions are driven largely by accurate luminosities enabled by the XP spectrum-based redshift, with some additional information coming from spectrum line widths, particularly for H$\beta$-based masses. In sum, we find that the spectra improve our black hole mass predictions over Gaia and WISE photometry alone, by 20\% in the RMSE, and add information beyond redshift, at the 10\% level, demonstrating moderate but extractable mass information in the XP spectrum.

\item We also find our predicted black hole masses to agree within 0.36 dex RMSE of RM measurements from a set of 20 reverberation mapping masses from the SDSS-RM and OzDES campaigns. For the 16 SDSS-RM measurements that also have an SDSS single-epoch mass, our predictions and the single-epoch masses have the same RMSE of 0.36 dex against RM with median residuals of $+0.34$ and $+0.26$ dex, respectively, demonstrating consistent information from low and higher-resolution single-epoch estimates.

\item We compute derived properties including bolometric luminosities, Eddington ratios, and accretion rates. Our bolometric luminosities are within $\sim$0.1 dex RMSE scatter of SDSS measurements from spectral fitting. 
\end{enumerate}

The results of this work inform future studies of AGN property estimation with current and upcoming low-resolution spectral surveys, beginning with the full sample of XP spectra available from Gaia DR4.

\section{Data Availability}
Our table of predicted properties and pipeline code are available upon request to the authors, and will be made public upon journal acceptance.

\begin{acknowledgments}

We are deeply grateful to our collaborators with whom productive scientific discussion enabled the progress of this analysis. We thank Jonas Chaves-Montero for useful early discussions about using the Gaia XP spectra for black hole mass estimation. We are grateful to our Quaia collaborators and thank the following members of the Quaia team: Giulio Fabbian, Nestor Arsenov, Jose Bermejo, Francesco Sinigaglia, Andras Kovacs, Abby Williams, Mina Ghodsi Yengejeh, and Júlia Laguna Miralles for their feedback throughout the development of the project. The authors are indebted to the members of the GFC group, including Phil Mansfield, Viraj Mandwakar, Christian Aganze, Chris Byrohl, Ani Chiti, and many more for their support and feedback throughout the development of this work. Highlights of this work were presented at the inaugural 2026 DESI summer fellowship program, and program mentors including Robert Kehoe gave helpful comments; we also thank Stephanie Juneau for highlighting other DESI $\mbh$ catalogs in preparation. The authors further acknowledge the role of productive discussion during the ``Quasar Bazaar'' Hack Week in February 2026, hosted at the Institute for Fundamental Physics of the Universe (IFPU) in Trieste, Italy.

This work has made use of data from the European Space Agency mission {\it Gaia} (\url{https://www.cosmos.esa.int/gaia}), processed by the {\it Gaia} Data Processing and Analysis Consortium (DPAC; \url{https://www.cosmos.esa.int/web/gaia/dpac/consortium}).
Funding for the DPAC has been provided by national institutions, in particular, the institutions participating in the {\it Gaia} Multilateral Agreement.
This publication makes use of data products from WISE, which is a joint project of the University of California, Los Angeles, and the Jet Propulsion Laboratory/California Institute of Technology, funded by the National Aeronautics and Space Administration.
We specifically use the unWISE coadds, produced by D. Lang, A.M. Meisner, and D.J. Schlegel.

This research made use of computational resources on the Sherlock cluster at Stanford. We would like to thank Stanford University and the Stanford Research Computing Center for providing computational resources and support that contributed to these research results. This work also used the resources of the SLAC Shared Science Data Facility (S3DF) at SLAC National Accelerator Laboratory. S3DF is a shared High-Performance Computing facility, operated by SLAC, that supports the scientific and data-intensive computing needs of all experimental facilities and programs of the SLAC National Accelerator Laboratory. SLAC is operated by Stanford University for the U.S. Department of Energy’s Office of Science. This research also used resources of the National Energy Research Scientific Computing Center, a DOE Office of Science User Facility supported by the Office of Science of the U.S. Department of Energy under Contract No. DE-AC02-05CH11231.

P.G. acknowledges the financial support of Stanford University's Vice Provost for Undergraduate Education (VPUE) via the Major Grant for undergraduate research which supported full-time work on this project in the 2026 summer term. K.S.F. and R.H.W. received support from the Kavli Institute for Particle Astrophysics and Cosmology at Stanford and SLAC and from the U.S. Department of Energy under contract number DE-AC02-76SF00515 to SLAC National Accelerator Laboratory.

Stanford University is situated on the ancestral and unceded land of the Muwekma Ohlone people. We are indebted to the indigenous communities to whom the territory we occupy continues to be of great significance.

A.B.K. and D.I. acknowledge funding provided by the University of Belgrade -- Faculty of Mathematics (the contract 451-03-33/2026-03/200104) through the grants by the Ministry of Science, Technological Development and Innovation of the Republic of Serbia. N.D. acknowledges support through an ``Erasmus Mundus Joint Master (EMJM)'' scholarship funded by the European Union in the framework of the Erasmus+, Erasmus Mundus Joint Master in Astrophysics and Space Science-MASS.

\end{acknowledgments}

\facilities{Gaia, WISE, NEOWISE, Sloan, Mayall, AAT}

\software{%
  NumPy \citep{numpy2020},
  SciPy \citep{scipy2020},
  Matplotlib \citep{matplotlib2007},
  IPython \citep{ipython2007},
  Astropy \citep{astropy2013, astropy2018, astropy2022},
  pandas \citep{pandas2010},
  PyTorch \citep{pytorch2019},
  scikit-learn \citep{sklearn2011},
  GaiaXPy \citep{gaiaxpy_2_1_5},
  dustmaps \citep{dustmaps2018},
  CMasher \citep{cmasher2020}%
}

\appendix
\section{Comparison of Input Feature Sets for Property Prediction}
\label{appendix:mega_heatmap}

\begin{figure*}[t!]
\includegraphics[width=\linewidth]{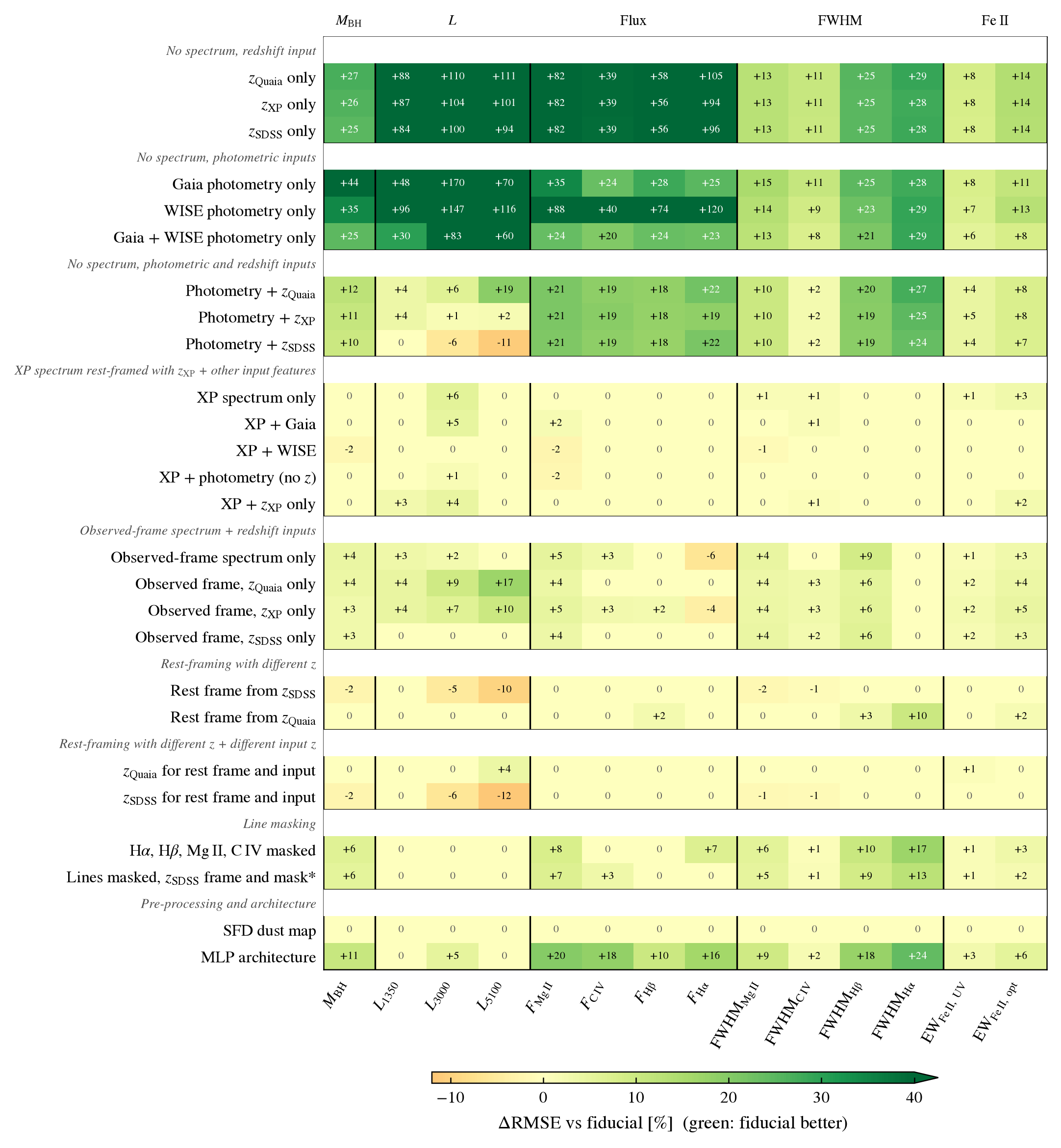}
\caption{Percent change in RMSE of property predictions with respect to the training labels, compared to that of the fiducial model (\S\ref{subsec:ml_methods_model_arch}) for models trained on a variety of other feature sets. The $y$-axis lists the input features on which each model variation was trained. Positive values, highlighted in green, denote that the fiducial model improves over the given variation (has lower RMSE), while orange indicates that it has worse performance (higher RMSE).} 
\label{fig:mega_heatmap}
\end{figure*}

In Figure~\ref{fig:mega_heatmap}, we document many alternative choices we tested and show their performance with respect to the fiducial model. For each property, we give the percentage change in RMSE with respect to the fiducial model's own RMSE from single-epoch labels. We find that networks trained on redshift or photometry alone perform significantly worse than the fiducial model across properties, as discussed in \S\ref{subsec:results_spec_props}. 
Further, we highlight the improvement from $z_{\rm XP}$ for property predictions over $z_{\rm Quaia}$: models utilizing our improved redshifts, whether to rest-frame shift the spectrum or as a scalar input, outperform a model trained on the original Quaia redshifts, particularly for luminosity properties. We also find that the spectrum rest-frame shifted with the true spectroscopic redshift, $z_{\rm SDSS}$, marginally outperforms the fiducial model on black hole masses.

The ``lines masked'' row highlights the results of our line-masking test as described in \S\ref{subsec:baseline_comp}, consisting of the fiducial network re-trained with the \ion{C}{4}, \ion{Mg}{2}, H$\beta$, and H$\alpha$ lines masked in the input spectrum, compared to a control with an equally large line-free segment of the continuum masked (\S\ref{subsec:baseline_comp}). We find that masking these four key emission lines degrades the line-width and line-flux predictions but leaves the continuum luminosities unchanged. 

Finally, we test model input and architecture choices. 
We document no change from adopting the SFD dust map for extinction correction instead of the CSFD dust map used in the fiducial pre-processing. 
We also test a multi-layer perceptron (MLP) as the neural backbone rather than a transformer. We find that this simpler model performs moderately worse, indicating that the attention mechanism of the transformer may contribute to our improved predictions.

\begin{deluxetable*}{llll}[t]
\tablecaption{Network configuration for the fiducial models.
\label{tab:config}}
\tablehead{\colhead{} & \colhead{} & \colhead{Property network} & \colhead{Redshift network}}
\startdata
\multicolumn{4}{l}{\textit{Input}} \\
 & Spectrum frame & rest frame (shifted with $z_{\rm XP}$) & observed frame \\
 & Pixels $\times$ channels & 512 $\times$ 2 (flux, coverage mask) & 343 $\times$ 2 (flux, coverage mask) \\
 & Flux normalization & global min--max & per spectrum (unit area) \\
 & Photometric inputs & 7 ($G$, BP--RP, BP--$G$, $G$--RP, $G$--W1, W1--W2, $z_{\rm XP}$) & none \\
\hline
\multicolumn{4}{l}{\textit{Architecture}} \\
 & Convolutional stem & Conv($k$=7, $s$=2, 16 ch) + Conv($k$=5, $s$=2, 64 ch) & Conv($k$=7, $s$=2, 64 ch) + Conv($k$=5, $s$=2, 256 ch) \\
 & Token dimension / tokens & 64 / 128 & 256 / 86 \\
 & Transformer layers / heads & 4 / 2 & 6 / 8 \\
 & Feed-forward width & 128 & 128 \\
 & Dropout (stem and transformer) & 0.019 & 0.135 \\
 & Head: hidden width / dropout & 256 / 0.1 & 64 / 0.5 \\
 & Output targets & 14 ($\log\mbh$ + 13 spectral properties) & 1 ($z$) \\
 & Trainable parameters & 423,566 & 3,129,217 \\
\hline
\multicolumn{4}{l}{\textit{Training}} \\
 & Loss (standardized targets) & mean squared error; each auxiliary target weighted 0.038 & Huber ($\delta=0.1\,\sigma$) \\
 & Optimizer & AdamW, lr $1.83\times10^{-4}$, weight decay $1.46\times10^{-5}$ & AdamW, lr $1.57\times10^{-4}$, weight decay $2.82\times10^{-6}$ \\
 & Batch size & 128 & 64 \\
 & Max.\ epochs / early-stop patience & 300 / 30 & 300 / 30 \\
 & Model selection & validation RMSE of $\log\mbh$ & validation RMSE of $z$ \\
 & Train / validation / test & 25,135 / 5,386 / 5,387 & 25,160 / 5,391 / 5,392 \\
 & Independent seeds & 3 & 3 \\
\hline
\enddata
\end{deluxetable*}

\section{Trained Model Configuration}
\label{appendix:trained_model_conf}

In Table~\ref{tab:config}, we summarize the inputs, architectures, and training parameters for the two fiducial networks used for the redshift and property-estimation tasks. We discuss the details of our model architectures and parameter choices in \S\ref{sec:methods_ml}. 
\clearpage
\bibliography{Quaia_MBH_fixed}{}
\bibliographystyle{aasjournalv7}
\end{document}